\documentclass[twocolumn]{aastex702}

\usepackage{amsmath, amssymb}
\usepackage{subcaption}
\usepackage{placeins}
\usepackage{float}

\begin{document}
 
\title{Spin Signatures in Polarized Black Hole Images from Horizon- and Disk-Threading Magnetic Fields}

\correspondingauthor{Kayla Carmical}
\author[0009-0008-2690-0994]{Kayla Carmical}

\affiliation{Department of Physics, Princeton University, Princeton, NJ 08544, USA}
\email[show]{kc2390@princeton.edu}
 
\author[0000-0003-2966-6220]{Andrew Chael}
\affiliation{Niels Bohr International Academy,
Niels Bohr Institute,
Blegdamsvej 17, DK-2100 Copenhagen Ø, Denmark}
\email{andrew.chael@nbi.ku.dk}
  
\begin{abstract}
Synchrotron images from general relativistic magnetohydrodynamic (GRMHD) simulations of low-luminosity accretion flows show clear trends in their total intensity and polarized image features with black hole spin $a_*$, but most semi-analytic models used to interpret these trends adopt either uniform or monopolar magnetic fields. 
We implement a general parameterized magnetic field and thermal synchrotron emission in the ray-tracing code \texttt{kgeo}
that interpolates between field lines anchored in the horizon and in the inner accretion disk. 
Our field model is described by two parameters: an index $p$ that interpolates between monopolar ($p=0$) and paraboloidal ($p=1$) poloidal field lines, and an index $n_I$ that sets the radial falloff of the current that generates the toroidal field. We normalize the current by the Znajek condition at the horizon and enforce continuity into the disk, so spin sets the toroidal field even on disk-threading field lines. We produce polarized 230\,GHz images of M87$^*$ across a range of $p$, $n_I$, and $a_*$ while holding the plasma velocity, temperature, and density power-law index fixed. 
Increasing $p$ shifts the emission outward and increases the ring diameter, while increasing $n_I$ suppresses field winding at large radii, slowing the evolution of the polarimetric phase $\angle\beta_2$ toward zero with spin. 
$\angle\beta_2$ shifts by $\approx180^\circ$ from $a_*\approx0$ to $a_*\approx1$ in the horizon-threading monopolar model ($p=0$, $n_I=0$), but only shifts by $\approx30^\circ$ in the disk-threading model with Keplerian-motivated current ($p=1$, $n_I=1/2$). 
Accurate spin inferences from Event Horizon Telescope (EHT) measurements of $\angle\beta_2$ and other horizon-scale image observables require exploring a broad range of magnetic field configurations in models fit to the observed data. 
\end{abstract}


\section{Introduction}
Black holes enable tests of general relativity, plasma physics, and radiative transfer in systems with strong gravitational fields. Strong gravitational lensing of surrounding emission produces a central brightness depression bounded by a bright ring or crescent~\citep{Falcke_2000}, and higher-order photon trajectories produce additional narrow subrings whose shape depends on the black hole spin $a_*$~\citep{Johnson2020}.
The Event Horizon Telescope (EHT) observations of M87$^*$~\citep{Akiyama_2019_I} and Sgr A$^*$~\citep{2022SgrA} have connected horizon-scale theory directly with observation. The images include a bright, asymmetric crescent resolved on angular
scales of tens of microarcseconds,\footnote{The angular gravitational
scale is $\theta_g \equiv r_g/D = GM/(c^2D)$, corresponding to
approximately $3.8~\mu{\rm as}$ for M87$^*$ and $5~\mu{\rm as}$ for
Sgr A$^*$. Thus, EHT angular scales of tens of microarcseconds probe
only a few gravitational radii from the black hole.} directly probing
curved spacetime and plasma dynamics within a few gravitational radii
of the horizon. The resulting brightness patterns and polarization signatures reflect the combined effects of Kerr spacetime, light propagation, plasma dynamics, synchrotron emission, and magnetic-field geometry. Relativistic Doppler boosting and gravitational lensing jointly shape the asymmetric crescent~\citep{EHTV19}, where the shape, size, orientation, and polarization encode information about the emitting plasma and magnetic-field geometry~\citep{EHTVIII21, 2024SgrAstarVIII}. 
Synthetic images from simulations and semi-analytic models provide a forward map from physical assumptions to image morphology, bridging theory and EHT observations.
 
General relativistic magnetohydrodynamic (GRMHD) simulations combined with general relativistic radiative transfer~\citep{Porth_2019,Prather_2023} 
self-consistently evolve the turbulent plasma and magnetic field near the horizon and provide an essential tool for interpreting EHT data. 
Synthetic EHT images from GRMHD simulations show clear trends with black hole spin.
In total intensity, the image asymmetry \citep{Bernshteyn2026} and position angle \citep{Conroy2026} are seen to evolve with spin as the 230\,GHz emission region moves closer to the black hole and experiences stronger frame-dragging. The strongest spin dependence, however, is seen in linear polarization.  
In magnetically arrested disk (MAD; \citealt{Narayan2003}) simulations, the phase of the second Fourier mode of the linear polarization ($\angle\beta_2$; \citealt{Palumbo_2020}) evolves monotonically toward zero with increasing spin, as the field becomes increasingly toroidal and the observed polarization becomes increasingly radial \citep{Chael2023,wong2025}. 
However, 
GRMHD simulations are computationally expensive,
and their coupled treatment of plasma and magnetic field dynamics makes controlled attribution of individual image features difficult. 

Semi-analytic models \citep[e.g.,][]{Falcke_2000,Broderick2005} implement simplified, parameterized models for horizon‑scale images,
isolating the effects of prescribed density, temperature, velocity, and magnetic-field geometry on the image observables.
Recent work has seen a renewed exploration of different semi-analytic models as a complementary approach to GRMHD image analysis. 
For example, \citet{Desire25} recently implemented a thermal synchrotron emission model with power-law radial profiles for the temperature, density, and magnetic field in the general relativistic ray-tracing code \texttt{AART} \citep{Avenda_o_2023} 
and found that semi-analytic models can effectively capture key qualitative features of GRMHD simulations, while also isolating the role of individual parameters. 

Most semi-analytic explorations of the effects of spin on black hole image observables adopt a single simple magnetic field prescription, such as a power-law profile in the field strength 
with a fixed angle between the field and photon wavevector \citep{Desire25}, a general uniform magnetic field geometry at a single radius \citep[e.g.,][]{Narayan2021, Gelles2021, Palumbo2022, Chang2024}, or a monopolar Blandford--Znajek model \citep[e.g.,][]{Chael2023, wong2025}. 

\citet{Saurabh25} recently compared the effects of several distinct field geometries in a semi-analytic radiatively inefficient accretion flow (RIAF) model and found that the field configuration has a significant observational signature
in both the total intensity morphology and polarization. Because they compare a finite set of prescribed magnetic field configurations, they cannot 
continuously explore the effects of the underlying parameters driving the magnetic field on the observed images. We are motivated to build on a similar framework and study how gradual changes in magnetic‑field structure, including the concentration of poloidal flux and the radial profile of the poloidal current that generates the toroidal field, correspond to changes in image morphology and polarization. In particular, we wish to understand whether the spin dependence of $\angle\beta_2$ seen in GRMHD simulations \citep{Palumbo_2020} and monopolar field models \citep{Chael2023} persists when the emitting field lines are anchored in the accretion disk rather than the black hole horizon.

In this paper, we
extend the general relativistic ray-tracing code \texttt{kgeo}\footnote{\url{https://github.com/achael/kgeo.git}} \citep{Chael2021}
by implementing a physically motivated prescription for thermal synchrotron emission from an accretion disk
coupled to a generalized parameterized magnetic-field geometry in the Kerr spacetime. 
We build a synchrotron emissivity model with the electron density and temperature following fixed power-law profiles and the magnetic field specified by a flux-concentration index $p$ and a current-falloff index $n_I$ to bridge geometries that were previously treated separately. The index $p$ interpolates between horizon-threading ($p=0$, monopolar) and disk-threading ($p>0$) poloidal field structures, while $n_I$ sets the radial profile of the current that generates the toroidal field. We fix the current at the horizon by the Znajek condition and take it to be continuous into the disk, following \citet{Tchekhovskoy_2008},
so spin sets the toroidal field even where emission arises on disk-threading field lines. Our model space includes the constant-current monopole ($p=0$, $n_I=0$) and disk-threading fields with a Keplerian-motivated current ($n_I=3/2-p$; \citealt{Tchekhovskoy_2008}), but we also explore a more general range of $p$ and $n_I$ motivated by fits of the field winding to GRMHD simulations \citep{wong2025}.

We use this framework to isolate how specific magnetic‑field parameters influence observables by systematically exploring the parameter space of $p$, $n_I$, and black hole spin $a_*$, focusing on observables relevant to EHT observations, including the ring diameter and width, azimuthal asymmetry, orientation angle, and the global polarization structure encoded in $\angle\beta_2$. 
 
Section~\ref{section:theory} defines the semi-analytic accretion, emission, velocity, and magnetic-field model; Section~\ref{section:methods} describes its numerical implementation and image analysis; Section~\ref{section:results} presents the resulting image and polarimetric trends; and Section~\ref{section:discussion} discusses the implications of the results and directions for future work. We conclude in Section~\ref{section:conclusion}.

\section{Semi-analytic Accretion Disk Model}
\label{section:theory}
 
\subsection{Kerr Geometry}
 
Synthetic black hole images are constructed using general relativistic ray tracing, where the trajectories of photons originating from the emitting plasma are traced to a distant observer in curved spacetime. We follow a standard approach to compute the intensity across the image plane, tracing the rays backward from the observer, assumed stationary at infinity, to the source, so each pixel corresponds to a null geodesic in the Kerr metric~\citep[e.g.,][]{Dexter16}. Due to strong gravitational light bending, the paths of photons orbiting near the black hole can loop around multiple times before escaping to infinity, creating higher-order photon rings. At millimeter wavelengths relevant to the EHT observations, the direct ($n=0$) image, forming the characteristic bright crescent, dominates the observed flux. In our images, we include all image orders from the direct ($n=0$) image to the $n=2$ subring~\citep{Desire25}.
 
\begin{figure*}[t]
\centering
    \includegraphics[width=0.9\textwidth]{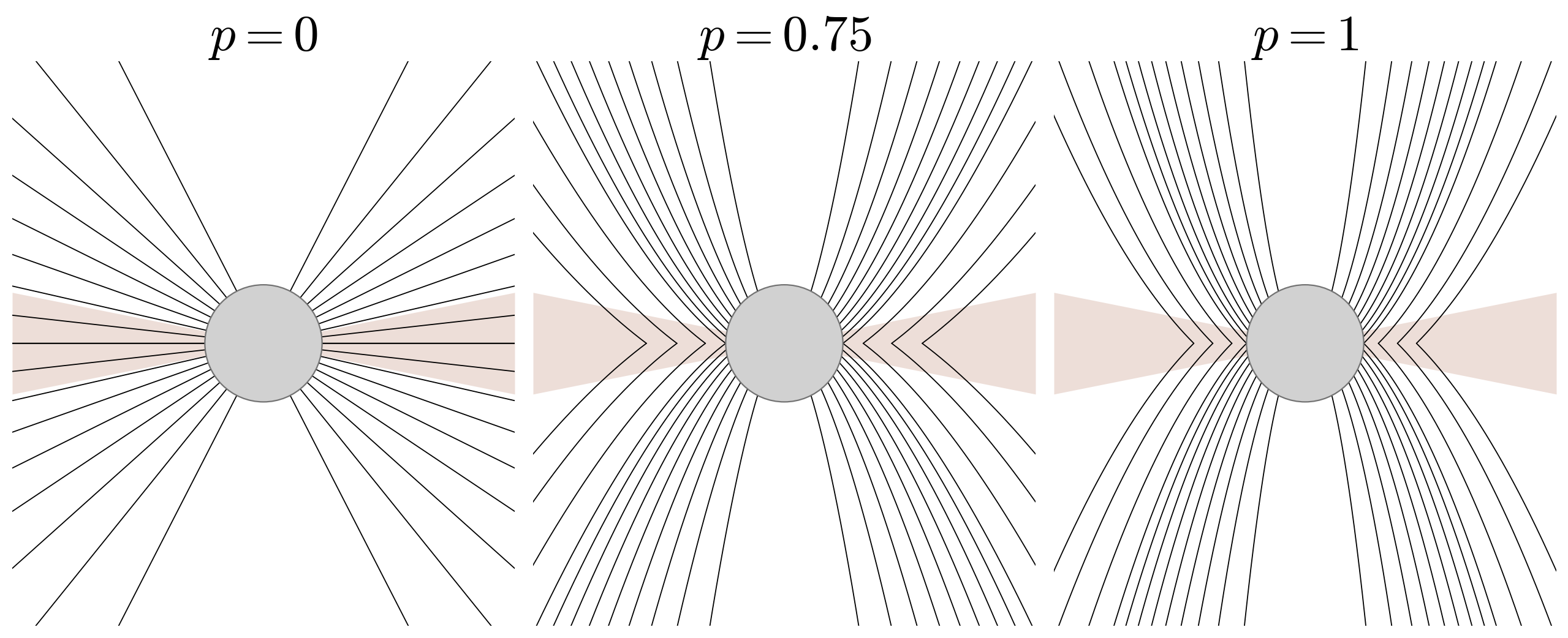}
    \caption{Schematic of the magnetic-field geometry threading the accretion disk for representative flux-concentration indices $p=0$, $0.75$, and $1$. For $p=0$, field lines in the equatorial emitting region thread the horizon, while for $p>0$ they are anchored in the disk.}
    \label{fig:ray_tracing}
\end{figure*}
 
We model the central gravitational source as a Kerr black hole with mass $M$ and spin $a$, giving the dimensionless spin $a_* \equiv \frac{a}{M}$ where $ 0 \le a_* < 1$. Photon trajectories are geodesics satisfying the null condition $ds^2 = 0$, where $ds^2$ is the line element in Kerr spacetime. In Boyer–Lindquist coordinates $(t,r, \theta, \phi)$ with $G=c=1$, the metric and Kerr scalars are defined as
 
\begin{equation}
\begin{split}
ds^{2} = &-\frac{\Delta}{\Sigma}\left(dt - a\sin^{2}\theta\,d\phi\right)^{2}
  + \frac{\Sigma}{\Delta}\,dr^{2} + \Sigma\,d\theta^{2} \\
  &+ \frac{\sin^{2}\theta}{\Sigma}
    \left[(r^{2}+a^{2})\,d\phi - a\,dt\right]^{2}.
\end{split}
\label{eq:kerr_metric_compact}
\end{equation}
 
\begin{equation}
\label{eq:metricabbrs}
\Sigma = r^{2} + a^{2}\cos^{2}{\theta}, 
\qquad
\Delta = r^{2} - 2Mr + a^{2}.
\end{equation}
 
In the non-rotating limit, $\Sigma$ reduces to $r^2$; for $a\neq0$, the $\cos^2\theta$ term breaks spherical symmetry. The vanishing of $\Delta$ defines the outer event horizon
 
\begin{equation}
r_{+} = M + \sqrt{M^{2} - a^{2}},
\end{equation}
which reduces to $r_+ = 2M$ in the non-rotating limit. The horizon is a causal boundary that separates events that can reach distant observers from those that cannot. 
Black hole spin drags inertial frames: locally nonrotating observers rotate relative to the observer at infinity with an angular velocity approaching the horizon angular velocity $\Omega_H$ as $r\rightarrow r_+$:
\begin{equation}
\Omega_{H} = \frac{a}{2Mr_{+}}.
\label{eq:ang_vel}
\end{equation} 

The background Kerr geometry governs the photon trajectories, redshift factors, and the transformation between lab-frame and fluid-frame quantities, directly entering the radiative transfer calculations.  
 
\subsection{Radiative Transfer}
\label{subsubsection:radtrans_theory}
 
The brightness of each image pixel at the coordinate location described by the apparent impact
parameters ($\alpha,\beta$), where the $\beta$ axis is aligned with the projected black hole spin axis,
is obtained by computing the specific intensity along the corresponding null geodesic. Below we define the general relativistic radiative transfer equation, which is written in terms of invariant quantities~\citep{Dexter16}
\begin{equation}
\frac{d\mathcal{I}_\nu}{d\lambda}
=
-\mathcal{K}_\nu\,\mathcal{I}_\nu
+\mathcal{J}_\nu ,
\end{equation}
where $\lambda$ is the affine parameter (normalized so the photon energy at infinity is unity) and the invariant quantities are related to their values in the emitter frame by
\begin{equation}
\mathcal{I}_\nu \equiv g^3I_\nu,\qquad
\mathcal{K}_\nu \equiv g^{-1}\kappa_\nu,\qquad
\mathcal{J}_\nu \equiv g^2j_\nu,
\end{equation}
 where the emission coefficient $j_\nu$ describes the energy emitted per unit time, volume, frequency, and solid angle, while the absorption coefficient $\kappa_\nu$, with units of inverse length, describes the attenuation of radiation as it propagates through the plasma. After the transfer through the plasma, the observed intensity is related to the emitted intensity by the dimensionless redshift factor
 
\begin{equation}
\label{eqn:redshift}
g \equiv \frac{\nu_{\rm obs}}{\nu_{\rm em}},
\qquad
I^{obs}_{\nu} \;=\; g^3 I^{em}_{\nu}.
\end{equation}
The redshift factor encodes the relativistic effects that produce the characteristic brightness asymmetry of the bright ring~\citep{Dexter16, Desire25}, including Doppler beaming---where emission is boosted on the side of the disk approaching the observer and dimmed on the receding side---as well as the gravitational redshift, where the photon energy is reduced as it climbs out from the gravitational potential. 
 
For low-luminosity black hole systems like $\text{M87}^*$, the emission originating from hot electrons within a few gravitational radii is described well by radiatively inefficient accretion flows (RIAFs), which accrete at rates far below the Eddington limit, preventing efficient radiative cooling. The RIAF disk is hot, geometrically thick, optically thin, and radiatively inefficient, meaning in general, photons escape the plasma without being reabsorbed. In this regime, the optical depth $\tau_\nu \ll 1$~\citep{NarayanYi1995,YuanNarayan2014}, so the transfer equation becomes purely accumulative:
\begin{equation}
\frac{d\mathcal{I}_\nu}{d\lambda}
=
\mathcal{J}_\nu .
\end{equation}
In addition to neglecting absorption, we also neglect Faraday rotation and conversion in our polarized radiative transfer. 

To obtain the total observed intensity, emission is integrated along the null geodesic and transformed to the observer's frame, and numerically becomes a discrete sum over $N$ emission points along the path where the emissivity coefficient depends on the given conditions at the radial location, assuming axisymmetry:

\begin{equation}
I_{\nu_{\rm obs}} \;=\; \sum_{k} g_k^{\,3}\,
j_{\nu}\!\left(r_k,g^{-1}_k\nu_{\rm obs},\theta_{B,k}\right)\,\ell_k,
\label{eq:Inu}
\end{equation}
where $r_k$ is the radial location of emission point $k$ along the geodesic, $g^{-1}_k\nu_{\rm obs}$ is the emitted frequency in the fluid frame, and $\theta_{B,k}$ is the fluid-frame angle between the photon wavevector and the magnetic field. The fluid-frame emissivity at each pass through the disk is multiplied by the redshift factor $g_k^3$ and $\ell_k$, the path length in the fluid frame through the emitting region:
\begin{equation}
\ell_k = \frac{h_k}{\cos\theta_{e,k}}, 
\end{equation}
where $h_k$ is the full height of the disk at the $k$th pass and $\cos\theta_{e,k}$ is the cosine of the fluid frame angle between the geodesic and the disk normal \citep{Cunningham1975, Narayan2021}. We assume the disk has a constant aspect ratio $h/r=0.1$. 

To compute the observed linear polarization, we take advantage of the fact that for synchrotron emission in the fluid frame, the polarization vector is perpendicular to both the photon wavevector and the magnetic field, $\mathbf{f}\propto\mathbf{k}\times\mathbf{b}$. Because we neglect absorption and Faraday effects, $\mathbf{f}$ is then parallel transported along each null geodesic. The \texttt{kgeo} code performs parallel transport analytically using the conserved Walker--Penrose constant \citep{WalkerPenrose1970} to obtain the observed electric-vector position angle on the image plane for each sub-image $k$; the Stokes parameters $Q,U$ of these sub-images are then summed directly following Equation~\ref{eq:Inu} to obtain the final polarized image. See \citet{Himwich2020} and \citet{Chael2026} for detailed descriptions of polarization transport in Kerr.

\subsection{Synchrotron Emission}
\label{subsubsection:emiss_theory}
 
The hot, magnetized plasma in the accretion flow emits synchrotron radiation as relativistic electrons gyrate around magnetic field lines~\citep{YuanNarayan2014,rybicki_lightman1979}. We make the simplifying assumption that all emission originates from the disk, lying in the $\theta = \frac{\pi}{2}$ plane, ignore contributions from the jet base~\citep{Dexter16,Desire25}, and use a prescribed velocity field. 

We assume a thermal electron distribution, characterized by the dimensionless electron temperature parameter~\citep{rybicki_lightman1979,mahadevan1996}, consistent with emission prescriptions commonly used in GRMHD-based imaging.~\citep{EHTV19}, 
 
\begin{equation}
\Theta_e(r) \equiv \frac{k_B T_e(r)}{m_e c^2},
\end{equation}
where $T_e(r)$ is the electron temperature distribution as a function of radius and $m_e$ is the electron rest mass. For $\Theta_e \gtrsim 1$, the electrons are relativistic, emitting synchrotron radiation in the presence of a magnetic field~\citep{rybicki_lightman1979,mahadevan1996}.

The critical synchrotron frequency in the
fluid frame is
\begin{equation}
\nu_c
=
\frac{3 e B(r)}{4\pi m_e c}
\Theta_e^2(r)
\sin\theta_B,
\end{equation}
where $\theta_B$ is the local angle between the photon wavevector and
the magnetic field. While the magnetic-field strength and
electron temperature depend only on radius, $\theta_B$ also varies
with the local field and photon-propagation directions with azimuth around the emission region.
 
\begin{equation}
j_{\nu}(r,\nu_{\rm em},\theta_B)
\;=\; \frac{n_e(r)\,e^2\,\nu_{\rm em}}{2\sqrt{3}\,c\,\Theta_e(r)^2}\;
\mathcal{I}_I\!\left(\frac{\nu_{\rm em}}{\nu_c(r,\theta_B)}\right),
\label{eqn:j_nu}
\end{equation}
 
Here, the emission coefficient is linear in $n_e(r)$, the number of radiating particles per unit volume in units of cm$^{-3}$, as electrons radiate incoherently in the optically thin limit, and $\mathcal{I}_I(x)$ is the dimensionless synchrotron kernel, which encodes the spectral shape of the synchrotron emission, is defined in Equation A15 and approximated by Equation A18 in~\citet{Dexter16} in terms of the ratio $x=\nu_{\rm em}/\nu_{c}$ (see also~\citealt{mahadevan1996}).

In our model, we assume a constant fractional polarization at the source, so that the emitted polarized intensity is proportional to $j_\nu$. We restrict our analysis to the polarization angle encoded in $\beta_2$ and do not consider the fractional polarization (Section~\ref{subsubsection: im_analysis}), so our results do not depend on this value. 

\subsection{Temperature and Density Model}
Following the established approach in semi-analytic models~\citep{Dexter16}, we adopt simple, parametric prescriptions for the plasma conditions by defining power-law profiles for the density and temperature. These profiles capture the monotonic radial decay for low-luminosity black hole systems~\citep{YuanNarayan2014}, 
 
\begin{equation}
\label{eq:density}
n_e(r) = n_{e0}\left(\frac{r}{R_0}\right)^{-\alpha_n},
\end{equation}

\begin{equation}
\label{eq:temperature}
T_e(r) = T_{e0}\left(\frac{r}{R_0}\right)^{-\alpha_T} .
\end{equation}
 
From observations, the intensity is dominated by emission originating from a distance of a few gravitational radii from the black hole, forming the bright ring~\citep{Desire25}. Accordingly, plasma quantities are normalized at a reference radius $R_0$ located within this emitting region~\citep{Dexter16}. We choose the reference values of the model parameters to approximate the profiles from GRMHD simulations of $\text{M87}^*$~\citep{Chael_2025}. Setting the reference radius to $R_0=5$ gravitational radii, the density and temperature reference values are $n_{e0} = 10^4$ $\text{cm}^{-3}$, $T_{e0} = 10^{11}$ K, and the power-law indices are $\alpha_n = 1.5$ and $\alpha_T = 0.7$, respectively. We find this choice reproduces EHT-like ring morphology in our images. In the model parameter study below, we rescale $n_{e0}$ in every model to enforce an overall flux density of 0.6\,Jy in each synthetic M87$^*$ image \citep{EHTC2025}. 

\subsection{Velocity Model}
\label{subsection:velocity}
The fluid velocity enters the image calculation through the redshift factor $g$ and the transformation of the magnetic field into the fluid frame used in the synchrotron emissivity. We adopt the parameterized equatorial inflow model introduced by \citet{Avenda_o_2023}, which allows the relative amounts of orbital motion and radial infall to be varied continuously.

We assume the emitting plasma moves on generic equatorial trajectories with four-velocity
\begin{equation}
u = u^t
\left(
\partial_t-\iota\,\partial_r+\Omega\,\partial_\phi
\right),
\label{eq:fourvelocity}
\end{equation}
where the angular velocity and radial-infall velocity are defined as
\begin{equation}
\Omega \equiv \frac{u^\phi}{u^t},
\qquad
\iota \equiv -\frac{u^r}{u^t}.
\label{eq:fluid_velocities}
\end{equation}

The model of \citet{Avenda_o_2023} uses three parameters $(\xi,\beta_r,\beta_\phi)\in[0,1]$ to allow for the sub-Keplerian rotation and radial inflow expected in hot accretion flows. The parameter $\xi$ rescales the Keplerian specific angular momentum,
\begin{equation}
\ell = \xi\,\ell_{\rm K},
\end{equation}
so that $\xi=1$ recovers Keplerian rotation, while $\xi<1$ corresponds to a sub-Keplerian flow \citep{Penna2013,Avenda_o_2023}. The parameters $\beta_r$ and $\beta_\phi$ independently control the radial and azimuthal components of the flow. As these parameters vary from zero to unity, the velocity components interpolate between geodesic radial infall from rest at infinity and the sub-Keplerian flow. When $\beta_r=\beta_\phi=0$, the model reduces to purely radial geodesic infall, whereas $\beta_r=\beta_\phi=1$ gives the sub-Keplerian solution. Taking $\xi=1$ in the latter limit recovers the circular Keplerian model of \citet{Cunningham1975}.

For all images in this work, we adopt $\xi=0.7$ and $\beta_r=\beta_\phi=0.9$, corresponding to a sub-Keplerian accretion flow with both rotational motion and radial infall. These dimensionless parameters are held fixed throughout the parameter-space exploration. We note that, as with most semi-analytic models of this type, our prescribed velocity is not consistent with the field-line angular velocity $\Omega_F$ used to define our magnetic field structure (Section~\ref{sec:magnetic_field}), making our model formally inconsistent with a degenerate, axisymmetric electromagnetic field (see Section 3 of \citealt{Chael2023} for a discussion).

\subsection{Magnetic Field Model}
\label{sec:magnetic_field}
 
The magnetic field plays a central role in shaping the brightness and polarization structure through the synchrotron emissivity, which depends on both the field strength $B$ and orientation $\theta_B$. Most semi-analytic models of low-luminosity accretion flows with prescribed global magnetic fields have explored 
either a single fixed field or a set of discrete field geometries \citep[e.g.,][]{Chael2023,Saurabh25}. By contrast, we parameterize the poloidal and toroidal components simultaneously, allowing us to systematically vary the flux-concentration index $p$ and current-falloff index $n_I$ and thereby explore a continuous family of mixed magnetic-field configurations. To model the magnetic field, we adopt a parameterization motivated by the properties of stationary, axisymmetric, degenerate electromagnetic fields \citep[e.g.,][]{Gralla_2014,Chael2023}. In this framework, the field is characterized by the poloidal magnetic-flux function
$\psi(r,\theta)=A_\phi(r,\theta)$, the poloidal current $I(\psi)$, and the field-line angular velocity $\Omega_F(\psi)$.

In Boyer--Lindquist coordinates, the lab-frame magnetic-field components $B^i\equiv \star F^{it}$ are
\begin{equation}
B^r = \frac{\partial_\theta \psi}{\sqrt{-g}},
\qquad
B^\theta = -\frac{\partial_r \psi}{\sqrt{-g}},
\label{eq:bpol}
\end{equation}
and
\begin{equation}
B^\phi = \frac{I}{2\pi\Delta\sin^2\theta},
\label{eq:bphi}
\end{equation}
where $g$ is the determinant of the Kerr metric and $\sqrt{-g}=\Sigma\sin\theta$. In the asymptotically flat limit, these poloidal components reduce to
the familiar curl of the azimuthal vector potential,
$\mathbf{B}_{\rm pol}=\nabla\times[(A_\phi/r\sin\theta)\,\hat{\boldsymbol{\phi}}]$. The flux function $\psi$ determines the poloidal magnetic-field geometry, while the current $I$ determines
the toroidal component. Going far from the black hole where spacetime is flat,  Equation~\ref{eq:bphi} reduces to the familiar Biot--Savart scaling for the magnetic field produced by a straight current-carrying wire, with $B^\phi B_\phi \propto I^2/(r^2 \sin^2\theta)$. 

\subsubsection{Poloidal Field}
We prescribe the poloidal flux function as
\begin{equation}
\label{eq:poloidal_flux}
\psi(r,\theta) = \frac{\psi_0}{2\pi}\left(\frac{r}{r_+}\right)^{p}
                 \left(1 - |\cos\theta|\right),
\end{equation}
which interpolates between radial, monopole-like ($p=0$) and
paraboloidal ($p=1$) field geometries
\citep{Saurabh25,Tchekhovskoy2010,Kolos2023}.
Intermediate values describe partially collimated fields. In particular,
$p\simeq0.75$ is motivated by numerical black-hole jet models
\citep{Tchekhovskoy_2008} and is consistent with the
quasi-parabolic collimation profile observed in the inner M87 jet
\citep{Hada_2013}. The dimensionless index $p\in[0,1]$ therefore controls the shape and
radial scaling of the poloidal magnetic field, where increasing $p$ produces
a more collimated geometry and a more slowly decaying poloidal field. 
 
In our model, we only consider emission from field lines passing through the equatorial
plane, $\theta = \pi/2$. The constant $\psi_0$ is the magnetic flux through
one hemisphere of the black hole horizon, since $\Phi_{\rm hemi} = 2\pi\left[\psi(r_+,\pi/2) - \psi(r_+,0)\right] = \psi_0$.

\subsubsection{Toroidal Field}
The toroidal magnetic field is set by the poloidal current $I$, which in exact solutions for stationary, degenerate magnetospheres is constant along field lines $\psi$. In the monopolar geometry, $p=0$, the equatorial plane is threaded by a single field line anchored on the horizon (horizon-threading geometry); when $p>0$, we consider emission from different field lines extending from the equatorial plane anchored in the disk at different values of $r>r_+$ (disk-threading geometry; Fig.~\ref{fig:ray_tracing}), so we do not generally expect $I$ to be constant in our emission region.
Instead, we prescribe a simple radial power law,
\begin{equation}
I(r) = I_{0}\left(\frac{r}{r_{+}}\right)^{-n_I},
\label{eq:Iplaw}
\end{equation}
where $n_I$ is the dimensionless current-falloff index, which controls how rapidly the toroidal component decreases
with radius. Larger $n_I$ values cause the current, and therefore the toroidal component, to decrease more rapidly, producing a more poloidally dominated field at large radii. 

This radial current prescription is motivated by simulations of disk-threading magnetic fields~\citep{Tchekhovskoy_2008}. In simulations of force-free jets with footpoints anchored in the accretion disk, they found
\begin{equation}
I \propto -\Omega_F\psi,
\label{eq:tchekhovskoy_condition}
\end{equation}
where they took the field-line angular velocity to be equal to the Keplerian angular velocity at the footpoint, $\Omega_F \propto r^{-3/2}$. Equation~\ref{eq:tchekhovskoy_condition} implies that for disk-anchored field lines with $p>0$, the natural power-law index for the radial current prescription is $n_I=3/2-p$. 
In our model grid, the Keplerian-motivated models are $(p,n_I)=(0.5, 1.0)$ and $(1.0, 0.5)$; the Keplerian value $(0.75, 0.75)$ falls between our grid points. By contrast, for the monopolar $p=0$ geometry, where the equatorial plane samples a single magnetic field line, the physical model has constant current $n_I=0$. 

Rather than strictly enforcing these relations, we adopt a more flexible approach and allow $n_I$ to take both positive and negative values in all models to explore different radial current behaviors, including scenarios where $n_I<0$ and the enclosed current increases with radius, as is seen in black-hole-anchored field lines slightly above and below the equatorial plane in simulations (e.g., \citealt{Tchekhovskoy_2008}, Fig.~7). 

\subsubsection{Field Normalization}
\label{sec:normalization}
In Boyer--Lindquist coordinates, the toroidal field $B^\phi$ diverges at the horizon. To obtain a physical solution where the toroidal magnetic field is regular in ingoing coordinates, the Znajek condition~\citep{Znajek} relating $I$, $\Omega_F$, and $\psi$ must be satisfied at the horizon. We use the Znajek condition to determine the normalization $I_0$ in Equation~\ref{eq:Iplaw}:
\begin{equation}
I_{0} = 2\pi(\Omega_F - \Omega_{H})\partial_{\theta}\psi\frac{2Mr_{+}\sin{\theta}}{\Sigma},
\label{eq:znajek}
\end{equation}
where all values are evaluated at $r=r_{+}$ and $\theta\rightarrow\pi/2$ (from above).\footnote{Because $\psi$ in Equation~\ref{eq:poloidal_flux} depends on $|\cos\theta|$, $B^r$ and $B^\phi$ reverse sign across the equatorial plane while $B^\theta$ is continuous. We evaluate all field components on the upper side of this equatorial current sheet. For $p=0$, the two sides differ only by an overall sign, which does not affect the emissivity or polarization; for $p>0$, the relative sign of $B^\theta$ and $(B^r,B^\phi)$ differs between the two sides, so this choice affects the field orientation in the emitting region.}
We set the field-line angular velocity in Equation~\ref{eq:znajek} to $\Omega_F=\Omega_H/2$, 
maximizing the outward electromagnetic energy flux and the efficiency of rotational energy extraction from the black hole~\citep{BlandfordandZnajek, Tchekhovskoy2010}.

For $p>0$, the field lines that thread the equatorial emission region are anchored in the disk rather than the horizon, so the Znajek condition does not strictly apply to them. 
We choose to require the current profile in Equation~\ref{eq:Iplaw} to
be continuous with the value it must take at the horizon, motivated by the force-free simulations of \citet{Tchekhovskoy_2008} (their Fig.~2). 
Because $\Omega_F$ is proportional to the horizon angular velocity $\Omega_H$, the toroidal-current normalization depends explicitly on black hole spin, even in models where the emitting field lines are anchored in the disk. At low spin, the toroidal component
nearly vanishes, and it grows relative to the poloidal field as
$a_*\to1$. 

More general models may not be continuous in $\Omega_F$ and $I$ between horizon-threading and disk-threading field lines. We adopt this prescription as a best-case scenario for polarimetric spin signatures in our models. For example, if we imagine that instead the current in the disk-threading field lines were discontinuous with the horizon value and were set by Equation~\ref{eq:tchekhovskoy_condition} with $\Omega_F=\Omega_K$, the toroidal field would depend on spin only very weakly through the Keplerian angular velocity $\Omega_K$ and the location of the innermost stable circular orbit.
Our model instead assumes continuity in the magnetic field profiles down to the horizon (as seen in MAD GRMHD simulations; \citealt{wong2025}) and enforces the same qualitative dependence of the toroidal field on black hole spin in all models, with differences arising in the rate of winding set by $n_I$ and the strength of the poloidal field set by $p$.

Finally, with $I_0$ set by the Znajek condition, the normalization $\psi_0$ in Equation~\ref{eq:poloidal_flux}
fixes the amplitude of all
three field components simultaneously.
We fix $\psi_0$ separately in each
model by normalizing the fluid-frame field strength at $R_0 = 5\,GM/c^2$ to
$B_0 = 10\,\mathrm{G}$ \citep{EHTVIII21}.
 
\subsubsection{Magnetic-Field Behavior}
To provide more intuition into the radial behavior of the field geometry far from the black hole, which is useful in the analysis of our model output, we note that the radial dependence of the poloidal $B_{\rm pol} = \sqrt{B^r B_r + B^\theta B_\theta}$ and toroidal $B_{\rm tor}=\sqrt{B^\phi B_\phi}$ components of the magnetic field far from the black hole are
\begin{equation}
B_{\rm pol} \propto r^{\,p-2},
\qquad
B_{\rm tor} \propto r^{-n_I-1}.
\end{equation}

\begin{figure*}[t]
    \centering
    \includegraphics[width=0.47\textwidth]{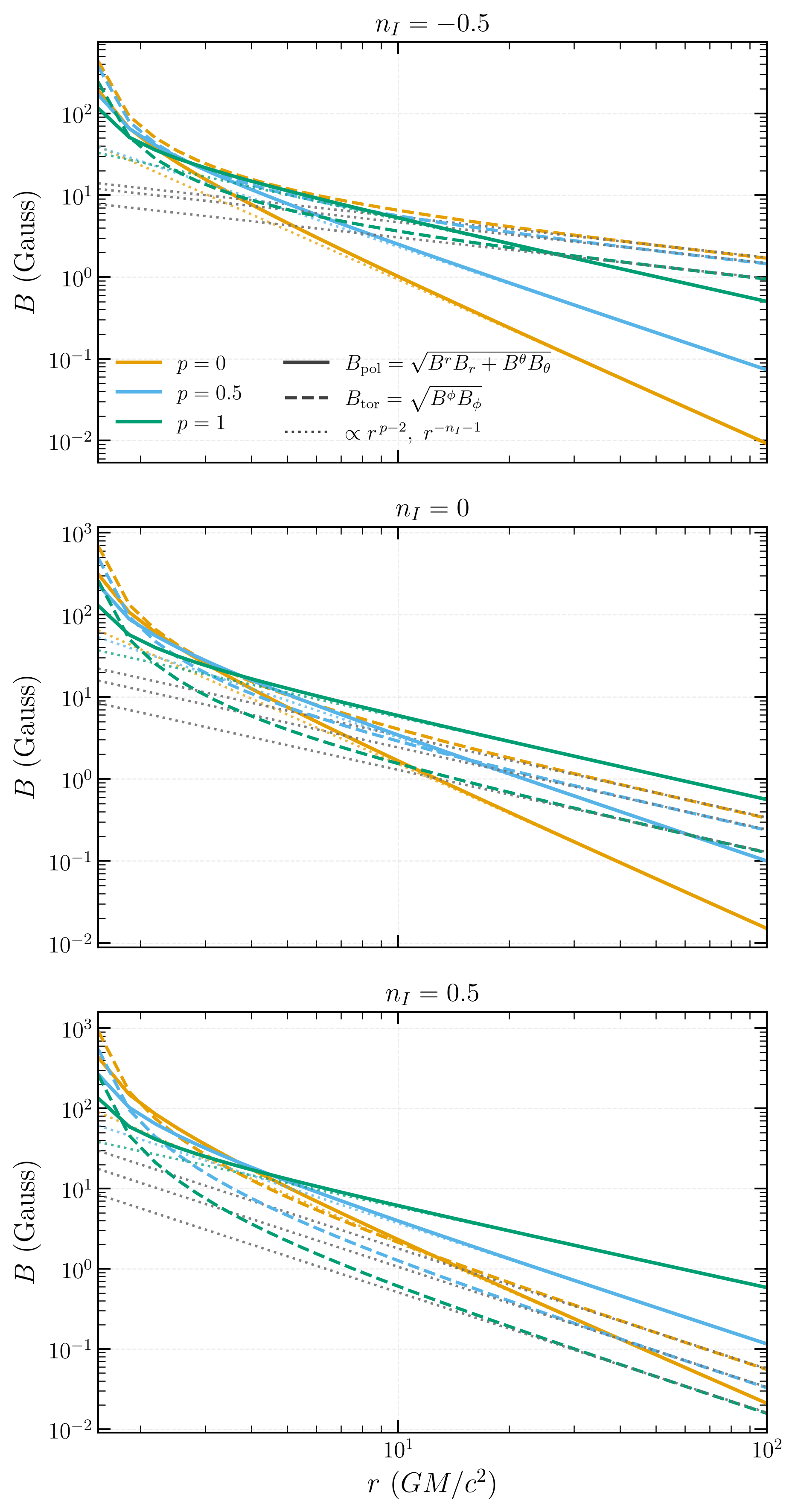}
    \hfill
    \includegraphics[width=0.47\textwidth]{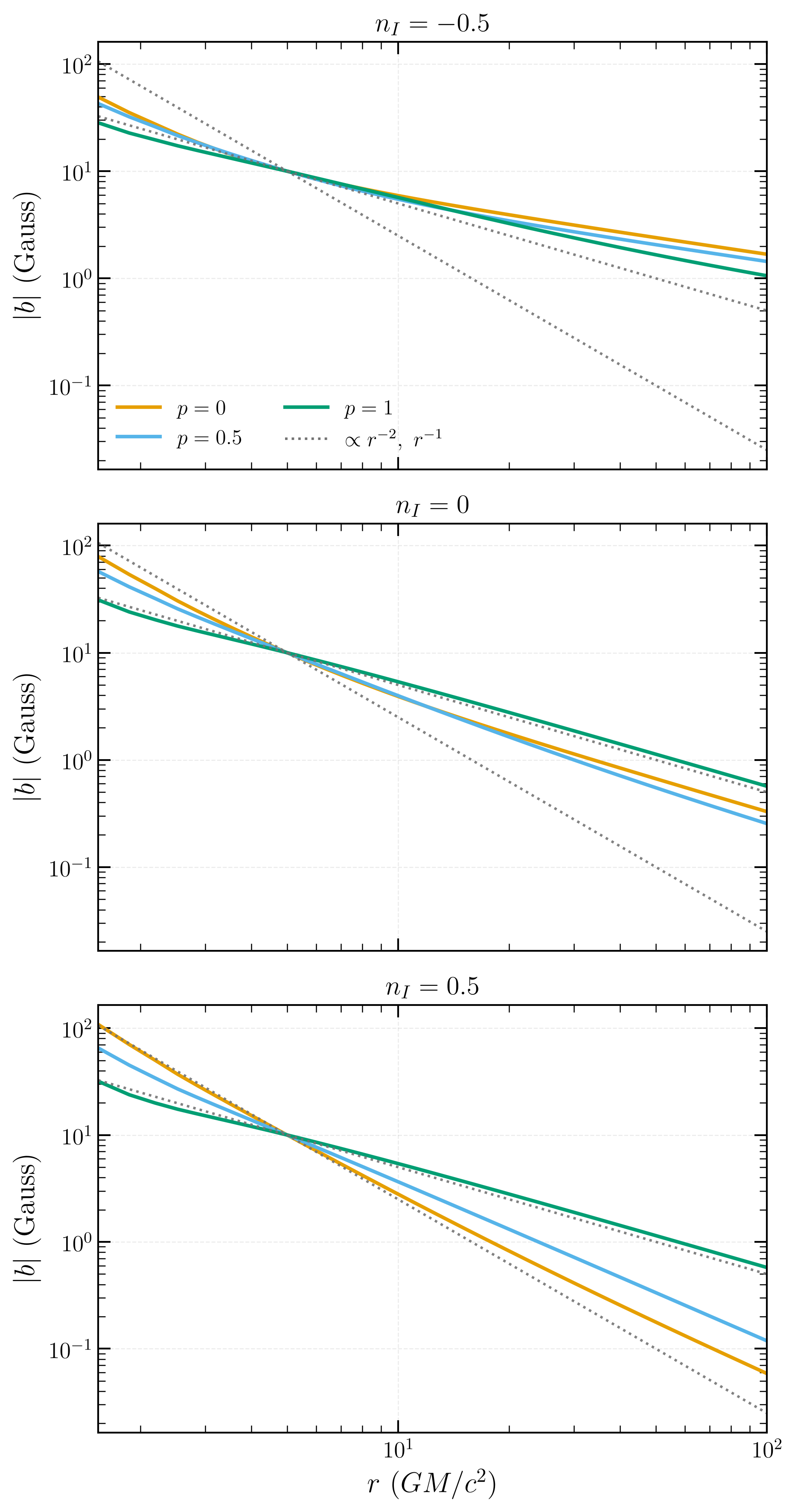}
     \caption{
    Radial behavior of the prescribed magnetic-field model, shown for three values of the current-falloff index $n_I$ (rows) and three values of the flux-concentration index $p$ (colors). \textit{Left:} poloidal and toroidal magnetic-field magnitudes in the Boyer--Lindquist lab frame, $B_{\rm pol}=\sqrt{B^rB_r+B^\theta B_\theta}$ (solid) and $B_{\rm tor}=\sqrt{B^\phi B_\phi}$ (dashed), with their asymptotic power-law scalings $\propto r^{\,p-2}$ and $\propto r^{-n_I-1}$ (dotted). \textit{Right:} total magnetic-field magnitude $|b|$ in the fluid frame, with $r^{-2}$ and $r^{-1}$ reference slopes (dotted). At large radii the fields approach the expected asymptotic scalings, while near the horizon relativistic effects produce departures from the flat-space behavior. All quantities are put in physical units by the normalization adopted for the imaging calculations, where the overall field amplitude $\psi_0$ is fixed separately for each model by setting the fluid-frame field strength at $R_0=5\,GM/c^2$ to equal $B_0=10\,\mathrm{G}$; the lab-frame components in the left panels have the same per-model scale factor. Both panels use a black hole spin $a_*=0.5$.
    }
    \label{fig:bfield_radial}
\end{figure*}

In Figure~\ref{fig:bfield_radial}, we compare the radial behavior of the
poloidal and toroidal magnetic-field strengths in both the lab and fluid
frames with the corresponding asymptotic power-law scalings. As
predicted, the lab-frame field components converge to the asymptotic
power-law slopes at large radii, while bending away from the simple
scaling relations close to the horizon, where relativistic effects
become important. As we increase $p$ from 0 to 1, the poloidal
component becomes increasingly dominant, falling off more slowly with
radius. When the poloidal field dominates, variation in $n_I$ produces
only subtle changes in the total field structure, reflecting the
subdominant role of the toroidal component in these cases.

Figure~\ref{fig:bfield_radial} also shows the corresponding total magnetic-field magnitude in the fluid frame, which is the quantity used
in the emissivity calculations. At large radii, the curves approach their asymptotic power-law behavior and separate primarily according to
$p$, reflecting the approximately flat spacetime and the dominant contribution of the poloidal field. Closer to the horizon, relativistic
effects and the transformation to the fluid frame produce departures from the simple power-law behavior and reduce the separation between
the curves. Increasing $p$ systematically shifts the curves upward at larger radii in relevant parameter regimes, as expected for
stronger poloidal fields that decay more slowly with radius. For larger $p$, the poloidal field falls off
slowly enough to remain dominant in the emitting region, and varying
$n_I$ produces only small changes in the total field magnitude. For
$p=0$, however, the monopole poloidal field decays as $r^{-2}$,
faster than the toroidal component for $n_I<1$, so the toroidal field
becomes dominant at larger radii and $n_I$ noticeably changes the
radial falloff of the total field. 

By examining these scalings, we expect that increasing $p$ mainly changes the localization of emission, while variation in $n_I$ primarily modifies the polarization structure through the continued toroidal twisting at larger radii.

\subsubsection{Comparison to GRMHD}
\begin{figure}[H]
    \centering    \includegraphics[width=0.48\textwidth]{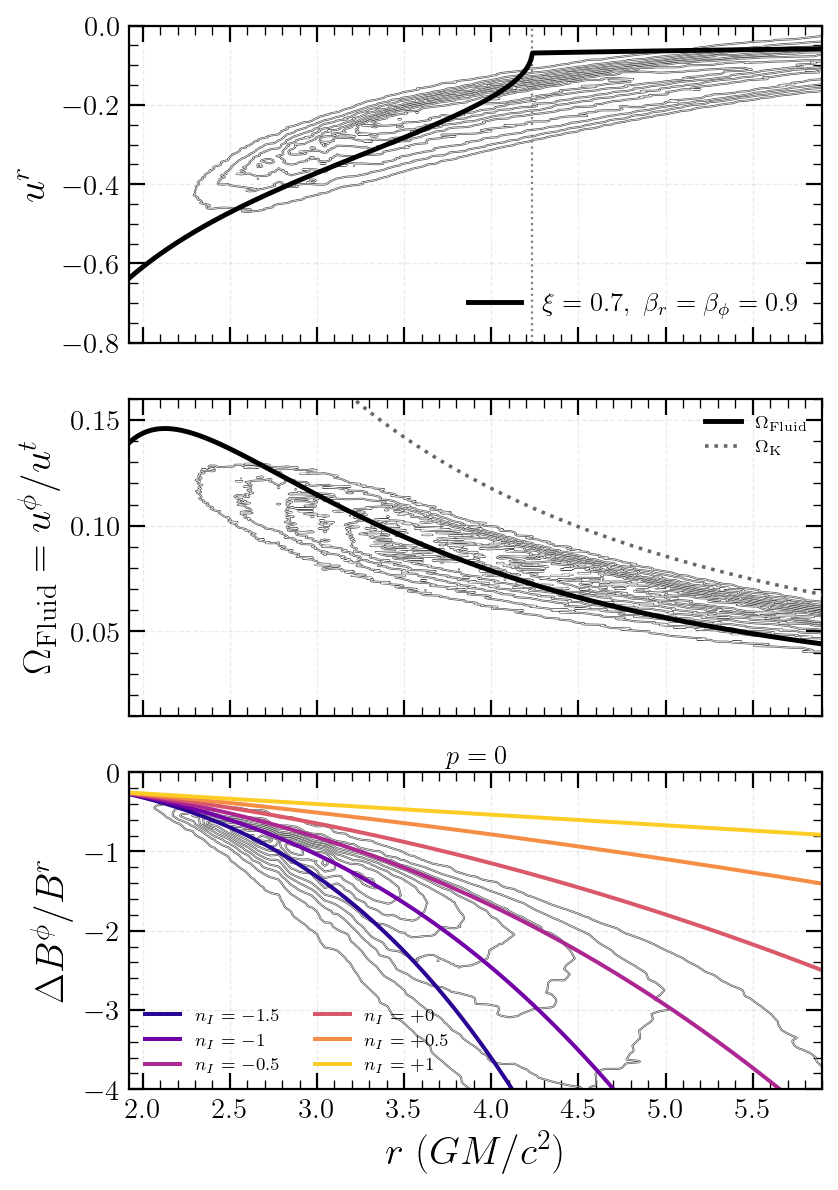}
    \caption{Comparison of the prescribed semi-analytic model with a time- and azimuthally averaged MAD GRMHD simulation of M87$^*$ at $a_*=0.5$ \citep{wong2025}. From top to bottom, the panels show the radial velocity $u^r$, fluid angular velocity $\Omega_{\rm fluid}=u^\phi/u^t$, and magnetic-field winding $\Delta B^\phi/B^r$ as functions of radius. Gray contours show the GRMHD distribution, while solid curves show the corresponding semi-analytic prescriptions. The velocity model uses $\xi=0.7$ and $\beta_r=\beta_\phi=0.9$; the lower panel varies $n_I$ at fixed $p=0$.}
    \label{fig:grmhd_comparison}
\end{figure}

Figure~\ref{fig:grmhd_comparison} compares the semi-analytic prescriptions with a time- and azimuthally averaged MAD GRMHD simulation of M87$^*$ at $a_*=0.5$
\citep{wong2025}. The upper two panels show the radial velocity $u^r$ and fluid angular velocity
$\Omega_{\rm fluid}=u^\phi/u^t$. The adopted velocity parameters $\xi=0.7$ and $\beta_r=\beta_\phi=0.9$ reproduce the broad radial behavior of the simulated flow, including increasing radial infall toward the horizon and sub-Keplerian rotation.

The lower panel shows the magnetic-field winding ratio $\Delta B^\phi/B^r$, where $\Delta$ is the metric function (\autoref{eq:metricabbrs}). Figure~\ref{fig:grmhd_comparison} compares the range of GRMHD simulation values for the winding ratio to our semi-analytic magnetic field model with $p=0$ and several values of $n_I$. Varying $n_I$ changes the radial persistence of the toroidal component and therefore spans a range of magnetic winding comparable to that present in the time-averaged GRMHD flow. Figure~\ref{fig:grmhd_comparison} shows that to match the field winding found in the GRMHD emission region we require a flat or even increasing trend in the poloidal current with radius, $n_I\lesssim0$. 
This comparison shows that the parameterized velocity and magnetic-field prescriptions capture representative radial trends while also providing the flexibility needed to vary their components independently.

\section{Implementation}
\label{section:methods}
 
\subsection{\texttt{kgeo} Code and Model Implementation}
\label{subsection:code_implementation}
 
We build on the \texttt{kgeo} code \citep{Chael2021},

which implements ray tracing and radiative transfer for a stationary, axisymmetric disk in the Kerr metric. Previously, \texttt{kgeo} relied on phenomenological emissivity models \citep[e.g.,][]{Gralla_2020}; here we implement thermal synchrotron emissivities in \texttt{kgeo} in the optically thin limit following Equation~\ref{eq:Inu} and \citet{Desire25}. We also implement our unified model for the toroidal and poloidal magnetic field behavior (Equations~\ref{eq:bpol},\ref{eq:bphi}) and couple it to both the Stokes $I$ emissivity and \texttt{kgeo}'s solution for the observed linear polarization from synchrotron radiation, taking into account parallel transport through the Kerr spacetime \citep{Chael2023}. 
 
The parameters of our model are summarized in Table~\ref{tab:params}. We use black hole parameters appropriate for M87$^*$: a mass $M = 6.5\times10^{9}\,M_\odot$ and mass-to-distance ratio $\theta_g = 3.82\,\mu$as, viewed at an inclination $\theta_o = 163^\circ$ by a distant observer observing at $\nu_{\rm obs} = 230$\,GHz. We use the sub-Keplerian model for the disk velocity with $\xi = 0.7$ and $\beta_r = \beta_\phi = 0.9$ for all images. Our density and temperature profiles are set by Equations~\ref{eq:density} and \ref{eq:temperature}, with 
$T_{e0} = 10^{11}$\,K at $R_0 = 5\,r_g$ and power-law indices $\alpha_n = 1.5$ and $\alpha_T = 0.7$. The magnetic field is normalized so that the fluid-frame field strength at $R_0$ is $B_0 = 10$\,G, and the plasma density $n_{e0}$ at $R_0$ is normalized so that each image has a total flux density of 0.6\,Jy at 230\,GHz \citep{EHTC2025}.
We vary the flux-concentration index $p \in \{0, 0.5, 0.75, 1\}$, the current-falloff index $n_I$ from $-1.5$ to $1.5$ in steps of $0.5$, and the spin $a_*$, with $a_* = 0.9$ as our fiducial value, while all other parameters are held fixed.

We determine the magnetic field components from Equation~\ref{eq:bpol} and Equation~\ref{eq:bphi} after fixing $\psi(r,\theta)$ (Equation~\ref{eq:poloidal_flux}) and  $I$ (Equation~\ref{eq:Iplaw}) through the power-law indices $p$ and $n_I$. 
We compute the fluid magnetic field $b^\mu$ from the lab-frame $B^i$ and four-velocity $u^\mu$ following \citet{Chael2023} and use the fluid-frame magnetic-field magnitude $|b|=\sqrt{b^\mu b_\mu}$ and angle $\theta_B$ between the fluid frame field and photon wavevector in our emissivity prescription.
For comparison, we also produce unpolarized images of each model in which the $\theta_B$ term in Equation~\ref{eqn:j_nu}
is fixed to $\sin\theta_B = \pi/4$, so the total intensity emissivity does not depend on the field orientation.
 
\subsection{Image Construction and Analysis}
\label{subsubsection: im_analysis}
 
Using the extended \texttt{kgeo} code, we construct synthetic images for systematically varied models specified using the modules above. All inputs and parameters are fixed except for the magnetic field indices, black hole spin, and flux normalization, including the image configuration, the black hole and observation parameters, the velocity prescription, and the emission model and plasma conditions. For each spin value in the set $a_*\in \{0.01, 0.25, 0.5, 0.75, 0.9, 0.998\}$ we vary the flux-concentration index $p$ over the values $\{0.0, 0.5, 0.75, 1.0\}$ and $n_I$ over the values $\{-1.5, -1.0, -0.5, 0.0, 0.5, 1.0, 1.5 \}$.

Once the images are flux-normalized, 
we convolve them with a circular Gaussian kernel with a $10\,\mu\mathrm{as}$ full width at half maximum (FWHM) to approximate the effects of finite angular resolution. This convolution suppresses fine-scale image and polarization structure while preserving the broader ring morphology, allowing us to examine whether the trends produced by variations in magnetic field geometry remain visible after observational blurring. The quantitative image statistics discussed below are extracted from these convolved images. 

The specific observables we focus on are given by the ring parameter definitions introduced in~\citet{Akiyama_2019_IV,Chael_thesis} for the analysis of EHT images, including the diameter $d$, width $w$, orientation angle $\eta$, and azimuthal asymmetry $A$. We also compute the complex coefficient of the second Fourier mode of the linear polarization $\beta_2$ \citep{Palumbo_2020}. Because our models do not include depolarization by absorption or Faraday rotation, we only examine the phase $\angle\beta_2$.  
The specific definitions of each observable are given in Appendix~\ref{app:stats_defs}. We compute the image parameters with the \texttt{REx} module of the \texttt{eht-imaging} code\footnote{\url{https://github.com/achael/eht-imaging}} \citep{Chael2016, Chael2018}.

\begin{deluxetable}{lll}
\tabletypesize{\footnotesize}
\tablewidth{0pt}
\tablecaption{Model parameters.\label{tab:params}}
\tablehead{
\colhead{Symbol} & \colhead{Description} & \colhead{Value(s)}
}
\startdata
\cutinhead{Black hole and observer}
$M$ & BH mass & $6.5\times10^{9}\,M_\odot$ \\
$r_g$ & Gravitational radius & $9.60\times10^{14}$\,cm \\
$D$ & Distance & $16.8$ Mpc \\
$\theta_g$ & Angular grav.\ radius & $3.82\,\mu$as \\
$a_*$ & Spin & 0.9 (fiducial) \\
 & & 0.01, 0.25, 0.5, \\
 & & 0.75, 0.998 \\
$\theta_o$ & Inclination & $163^\circ$ \\
$r_o$ & Observer distance & $\infty$ \\
$\nu_{\rm obs}$ & Frequency & 230\,GHz \\
$F_{230}$ & Total flux density & 0.6\,Jy \\
\cutinhead{Image and ray tracing}
$n_{\max}$ & Max.\ ring order & 2 \\
FOV & Image extent & $\pm15\,\theta_g$ \\
$N_{\rm pix}$ & Image size & $512\times512$ \\
$\Delta\theta$ & Pixel size & $0.224\,\mu$as \\
$\theta_{\rm blur}$ & Blurring beam & $10\,\mu$as FWHM \\
\cutinhead{Plasma and emission}
$R_0$ & Reference radius & $5\,r_g$ \\
$n_{e0}$ & Density at $R_0$ & 
flux norm. \\
$\alpha_n$ & Density index & 1.5 \\
$T_{e0}$ & Temperature at $R_0$ & $10^{11}$\,K \\
$\alpha_T$ & Temperature index & 0.7 \\
$h/r$ & Disk aspect ratio & 0.1 \\
\cutinhead{Magnetic field}
$p$ & Flux concentration & 0, 0.5, 0.75, 1 \\
$n_I$ & Current falloff & -1.5, -1, -0.5, \\
& & 0, 0.5, 1, 1.5 \\
$\Omega_F$ & Field-line ang.\ vel. & $\Omega_H/2$ \\
$I_0$ & Current norm. & Znajek cond. \\
$B_0$ & $|b|$ at $R_0$ & 10\,G \\
\cutinhead{Fluid velocity}
$\xi$ & Sub-Keplerian factor & 0.7 \\
$\beta_r$ & Radial parameter & 0.9 \\
$\beta_\phi$ & Azimuthal parameter & 0.9 \\
\enddata
\tablecomments{Only $p$, $n_I$, and $a_*$ vary between models. The density $n_{e0}$ is normalized in each model so that the 230 GHz flux density $F_{230}=0.6$ Jy}
\end{deluxetable}

\FloatBarrier          
\section{Results}
\label{section:results}

We present the results of the parameter-space exploration, examining how the prescribed magnetic field geometry and black hole spin influence the horizon-scale image morphology and polarization. All images are generated at 230\,GHz and at a fixed viewing inclination $\theta_o=163^\circ$. We first examine the dependence on the magnetic field parameters $p$ and $n_I$ at the fiducial spin $a_*=0.9$, and then extend the analysis across different black hole spin values to determine how the sensitivity of the observables depends on the underlying magnetic field geometry. The same image-analysis pipeline is used to extract all the quantitative observables in the resulting figures below.
 
\subsection{Bright-Ring Morphology and Polarization}

\begin{figure*}[t]
    \centering
    \includegraphics[width=0.48\textwidth]%
        {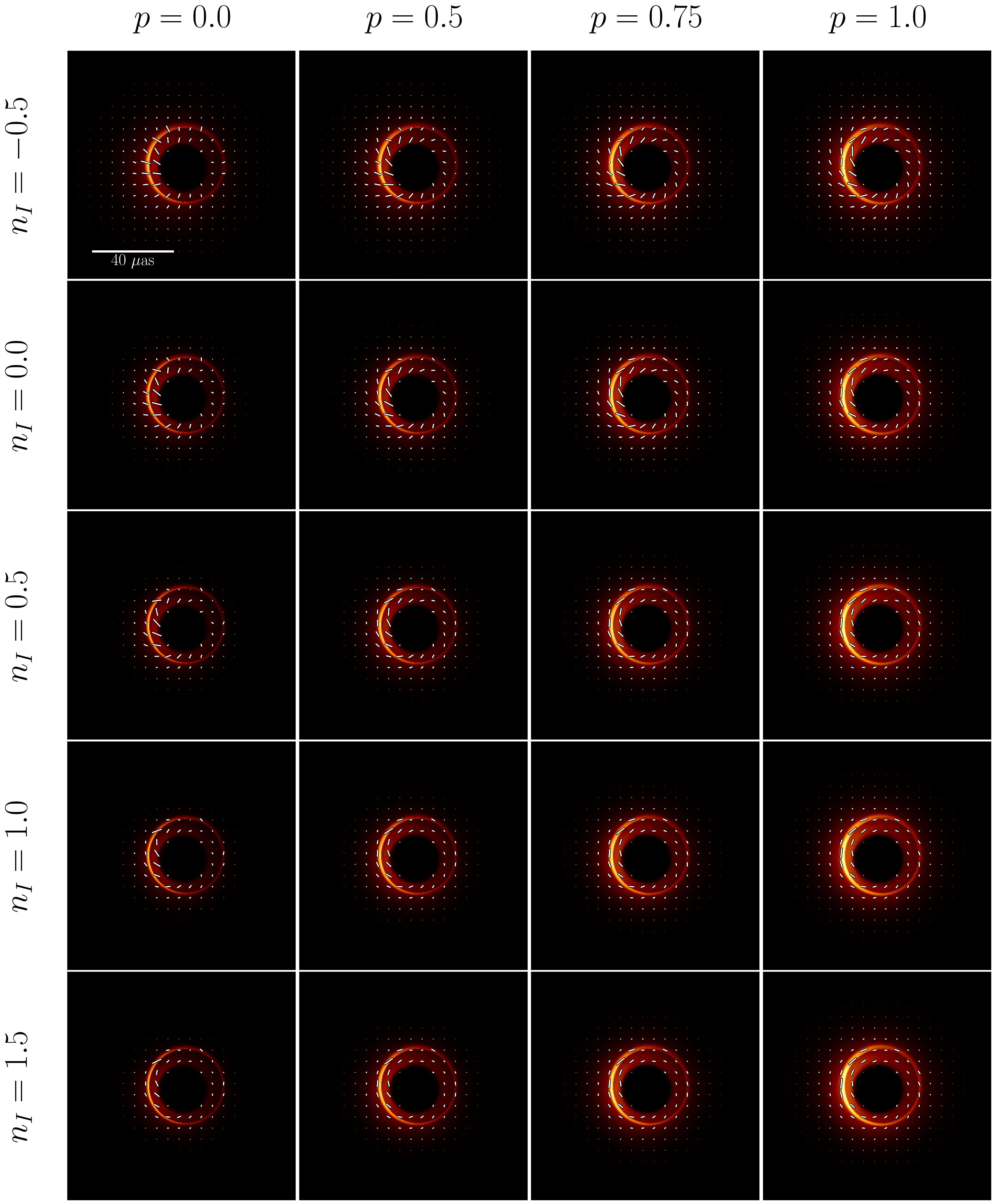}
    \hfill
    \includegraphics[width=0.48\textwidth]%
        {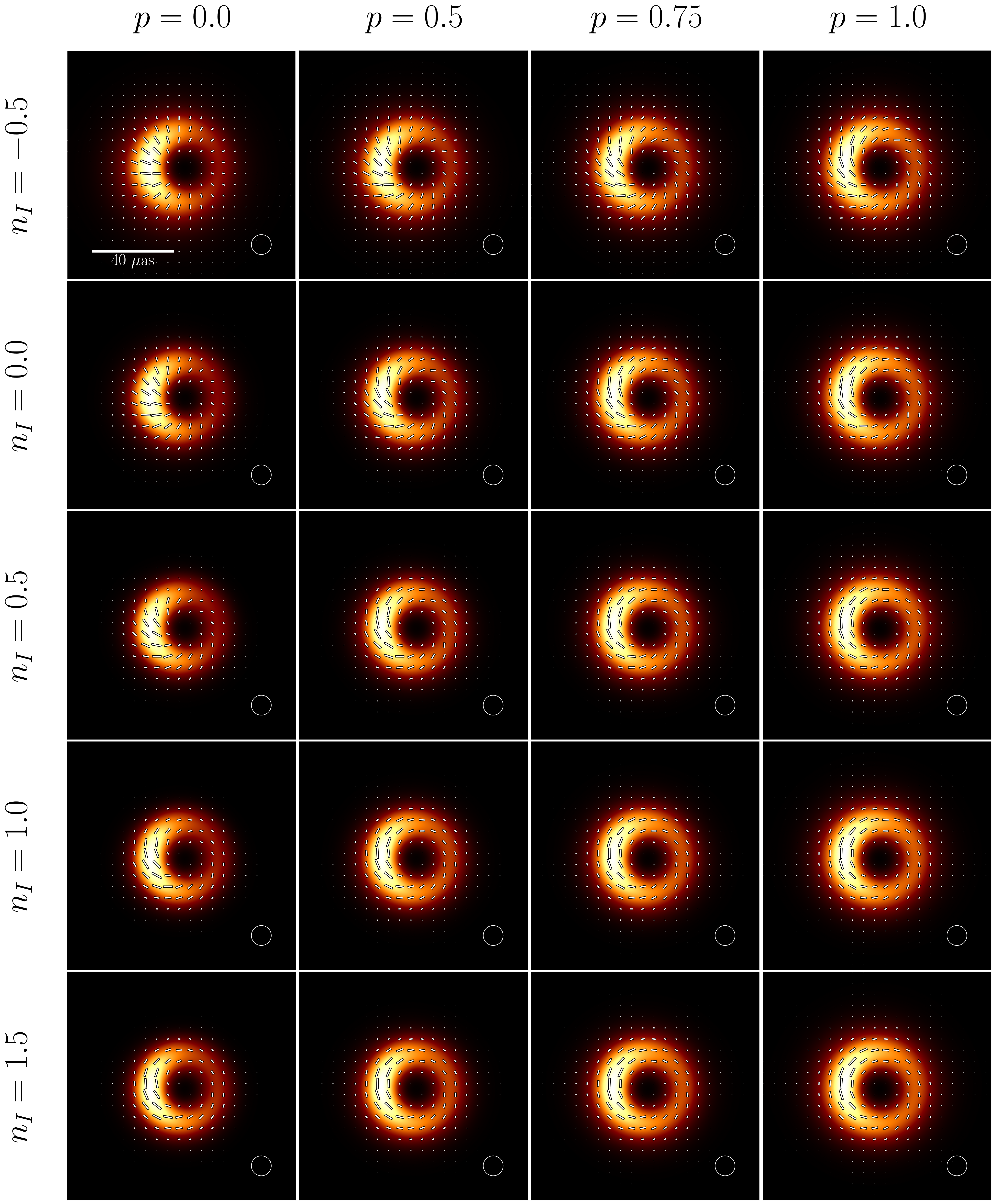}

    \caption{Model images at fixed spin $a_*=0.9$ for varying magnetic field parameters $p$ (columns) and $n_I$ (rows). Polarization ticks indicate the projected polarization orientation. \emph{Left:} the images as ray traced. \emph{Right:} the same images, each convolved with a $10\,\mu\mathrm{as}$ FWHM Gaussian kernel to approximate the angular resolution of EHT observations.}
    \label{fig:disk_grid}
\end{figure*}

Across the image grid in Figure~\ref{fig:disk_grid}, the characteristic
morphological feature is a central brightness depression surrounded by a
bright, asymmetric crescent. The overall ring-like structure is preserved
across the magnetic field configurations, while both the radial
brightness distribution and the azimuthal concentration of the emission
vary systematically with $p$ and $n_I$. 

At fixed $n_I$, increasing $p$ produces a broader bright region that extends to larger radii, which follows from the slower radial falloff of the magnetic field strength with increasing $p$ (Figure~\ref{fig:bfield_radial}). The more slowly decaying poloidal field with increasing $p$ changes both the radial and pitch-angle weighting of the synchrotron emission, producing a broader and generally less asymmetric crescent. The poloidal field increasingly dominates the emitting region at larger $p$, and the change in field orientation alters how the synchrotron emissivity is weighted around the ring, lowering the
contrast between the bright and faint sides. In the lower $p$
models, the emission concentrates closer to the horizon and produces a more
compact, asymmetric crescent. Varying $n_I$ has a weaker effect on
the total intensity images, with smaller and negative $n_I$ producing a slightly more pronounced bright side, where the toroidal field persists to larger radii. These changes in the location and contrast of the
brightest portion of the crescent indicate that the magnetic field
geometry modifies the observed intensity distribution even when the
spacetime and velocity prescriptions are held fixed.   

The polarization structure also evolves systematically across the image grid. At fixed $n_I$, increasing $p$ suppresses the strongly wound spiral pattern and produces a more azimuthally ordered polarization morphology. Variation in $n_I$ produces a complementary trend, where at fixed $p$, increasing $n_I$ causes the toroidal magnetic-field component to decay more rapidly with radius, reducing the winding of the polarization pattern. Conversely, models with smaller $n_I$ show a more pronounced spiral structure where the toroidal field persists to larger radii. These qualitative changes demonstrate that the polarization morphology is sensitive to the relative poloidal and toroidal contributions to the magnetic field. This behavior is quantified below using the polarimetric phase $\angle\beta_2$.

To examine whether these qualitative differences persist after accounting for the limited angular resolution of the EHT, we convolve the images with a $10~\mu{\rm as}$ FWHM circular Gaussian beam,\footnote{The nominal resolution of the EHT array at 230\,GHz is $20\,\mu$as; a $10\,\mu$as beam used in this work represents a reasonable $2\times$ superresolution factor achievable with modern imaging algorithms \citep{EHTC2025}.}
as shown in the right side of Figure~\ref{fig:disk_grid}. The convolution smooths the narrow brightness features and suppresses fine structure in the polarization ticks, reducing the contrast between different models. Nevertheless, the differences in crescent morphology and polarization organization remain visible across the parameter grid. Thus, the signatures associated with variations in $p$ and $n_I$ are not limited entirely to unresolved and very fine structure.

\begin{figure*}[p]
    \centering
    \includegraphics[width=0.58\textwidth]%
        {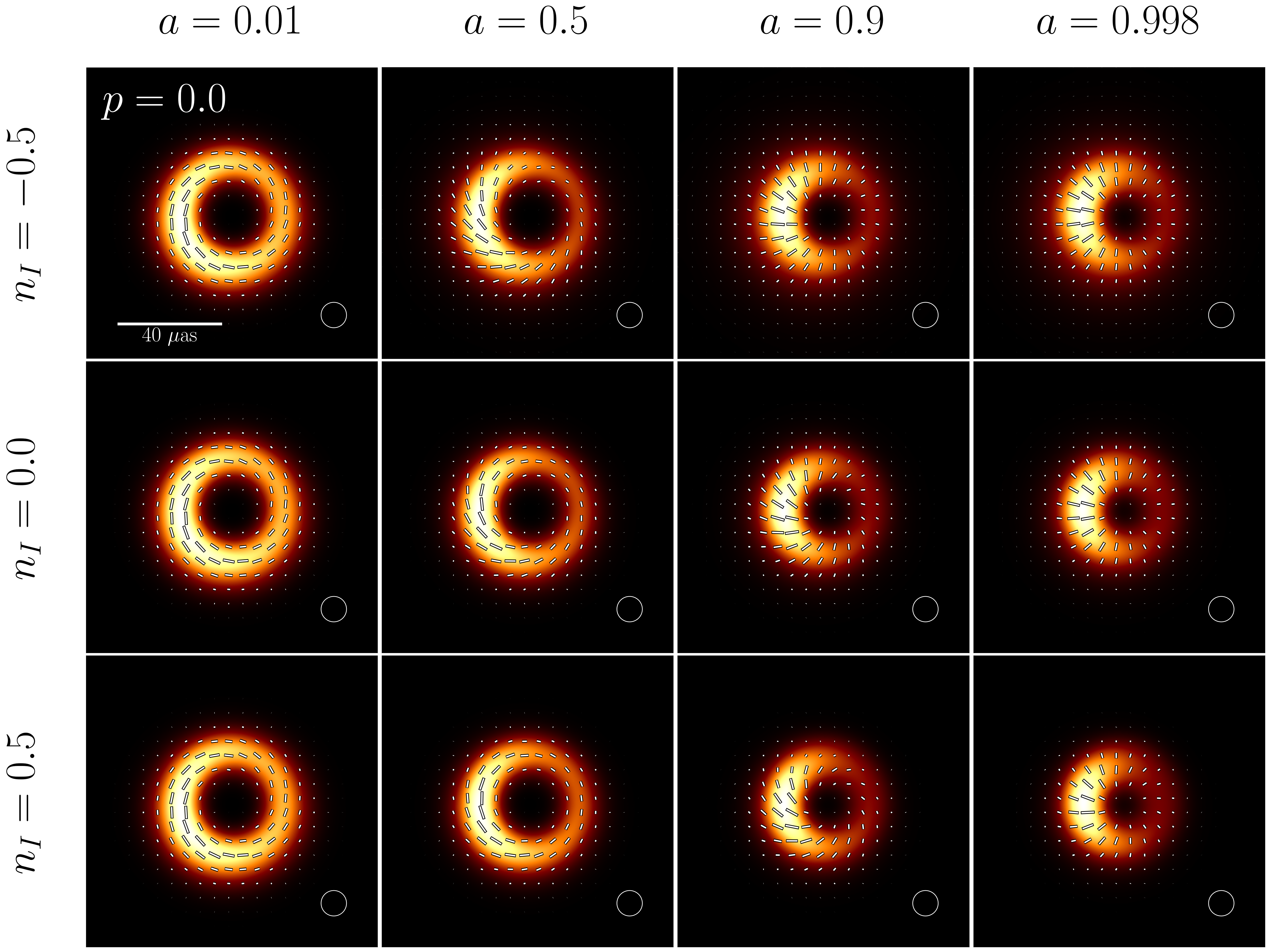}

    \vspace{1.5ex}

    \includegraphics[width=0.58\textwidth]%
        {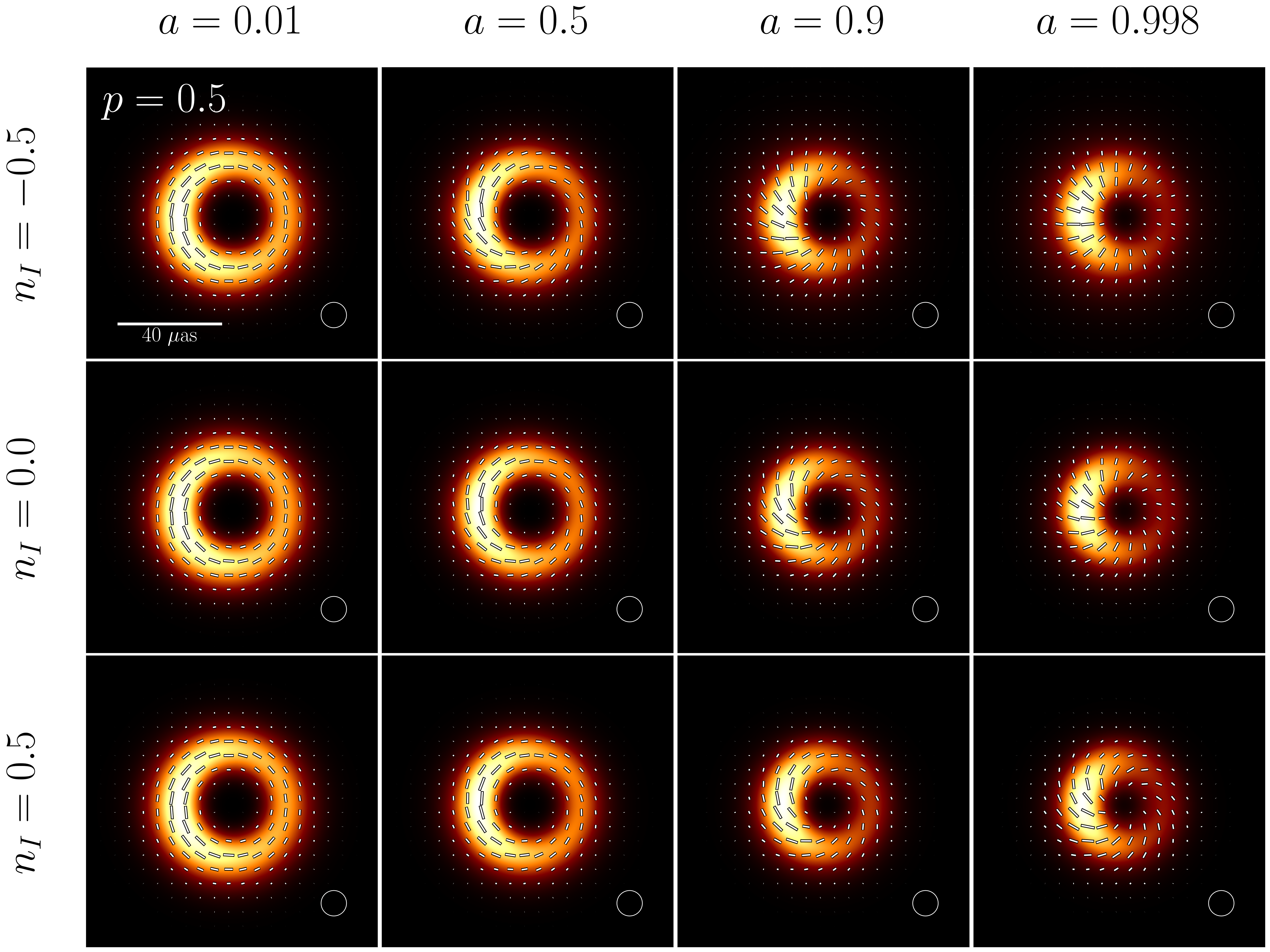}

    \vspace{1.5ex}

    \includegraphics[width=0.58\textwidth]%
        {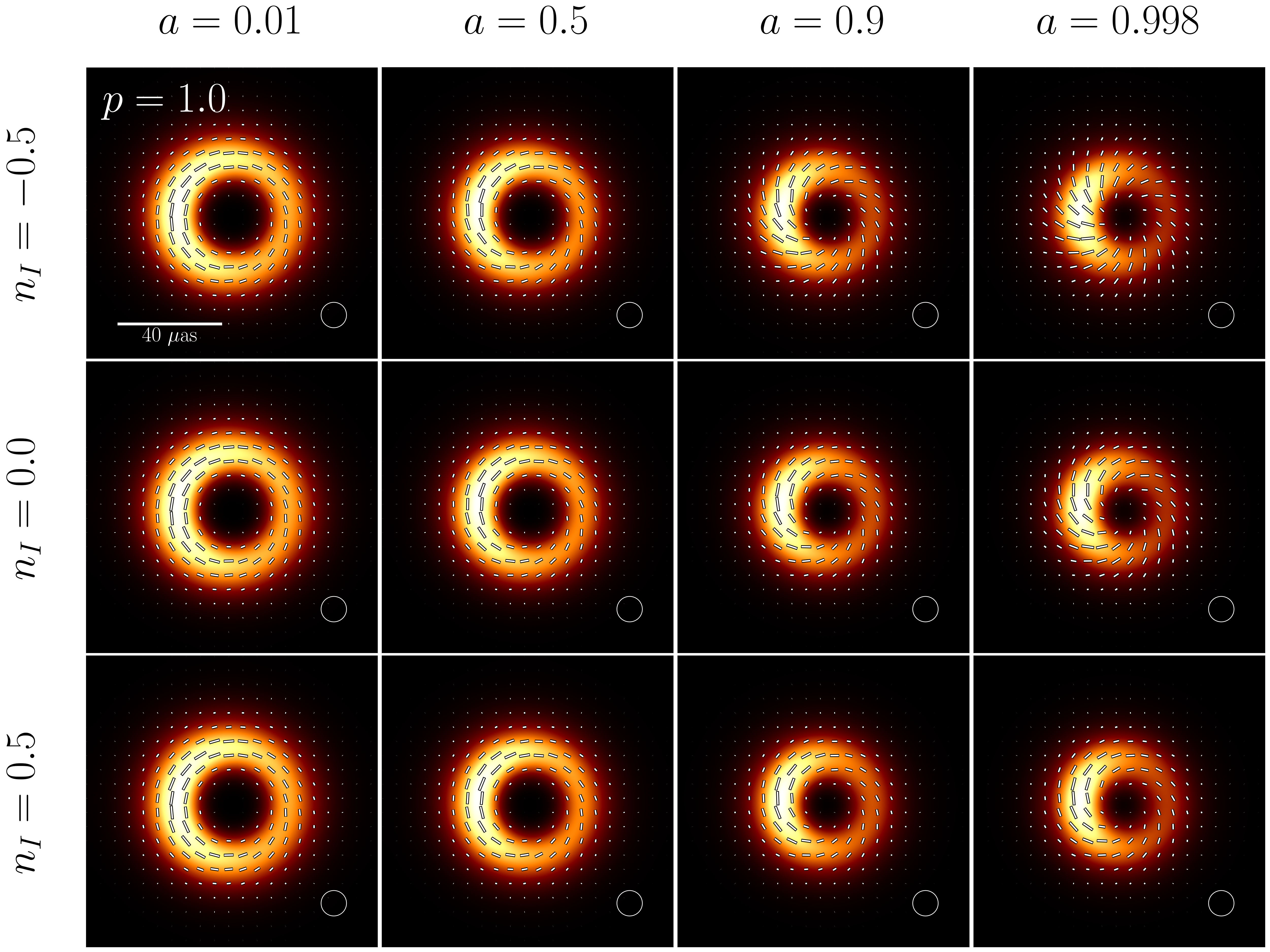}

    \caption{Blurred model images for varying current-falloff index $n_I$ (rows) and black hole spin $a_*$ (columns), shown at three values of the flux-concentration index: $p=0$ (top), $p=0.5$ (middle), and $p=1$
    (bottom). Images are convolved with a $10\,\mu\mathrm{as}$ FWHM Gaussian kernel, and polarization ticks indicate the projected polarization orientation.}
    \label{fig:disk_grid_p_stack}
\end{figure*}

Figure~\ref{fig:disk_grid_p_stack} extends the comparison across black hole spin and includes the $n_I=-0.5$ model, where the current increases outward. Across all field geometries, increasing $a_*$ produces a more compact and azimuthally concentrated bright crescent, while the strength of this evolution depends on the magnetic field parameters. The polarization response to spin is particularly large for the lower-$p$ model, where the polarization pattern changes substantially between the low and high spin cases, while the higher $p$ model keeps a more ordered polarization structure across the spin range.

The $n_I<0$ models represent a regime where the current
increases with radius, so the toroidal magnetic field decays more slowly and remains dominant over a larger part of the emitting region.
These are also the models whose field winding best matches data from the GRMHD emission region in Figure~\ref{fig:grmhd_comparison}.
The $n_I=-0.5$ images show the most persistent toroidal signatures, including more strongly wound polarization structure, especially at low $p$. As $p$ increases and the poloidal component becomes more dominant, the differences between the $n_I$ cases become less pronounced.

Together, the image grids show that the polarization morphology
responds systematically to magnetic field geometry and black hole spin. Models with smaller $n_I$, including the negative $n_I$ regime, retain a stronger toroidal component and demonstrate more tightly wound spiral polarization, while increasing $n_I$ produces a more ordered pattern. Variation in $p$ changes the radial brightness distribution, polarization structure, and the strength of the response to spin. These qualitative trends motivate the quantitative analysis of ring morphology, asymmetry, polarization, and spin dependence presented in the next section.

\subsection{Behavior of Observables}

To examine the trends in the image morphology and polarization signature more quantitatively, we analyze several image statistics, which are extracted as discussed in Section~\ref{section:methods}. For the following diagnostics, we focus on models in which the synchrotron emissivity is computed with its full $\theta_B$ dependence, because these capture the magnetic field effects that are central to this work. We also compare models including the $\theta_B$-dependence with unpolarized models where $\sin\theta_B$ is fixed to a constant value (Section~\ref{subsection:code_implementation}), analogous to the treatment in \citet{Desire25}. 
This comparison isolates the effect of the directional synchrotron weighting on the azimuthal brightness structure produced by magnetic field orientation from that arising primarily through relativistic Doppler boosting. We compare the pitch-angle-dependent models against the versions with $\sin\theta_B$ fixed for the asymmetry $A$ and orientation angle $\eta$: for the remaining observables, we present only the physically complete $\theta_B$-dependent results. For clarity, we only show results from a subset of our model grid: $p\in\{0,0.5,1\}$ and $n_I\in\{-0.5,0,0.5, 1\}$.

\begin{figure*}[t]
    \centering
    \includegraphics[width=\textwidth]%
        {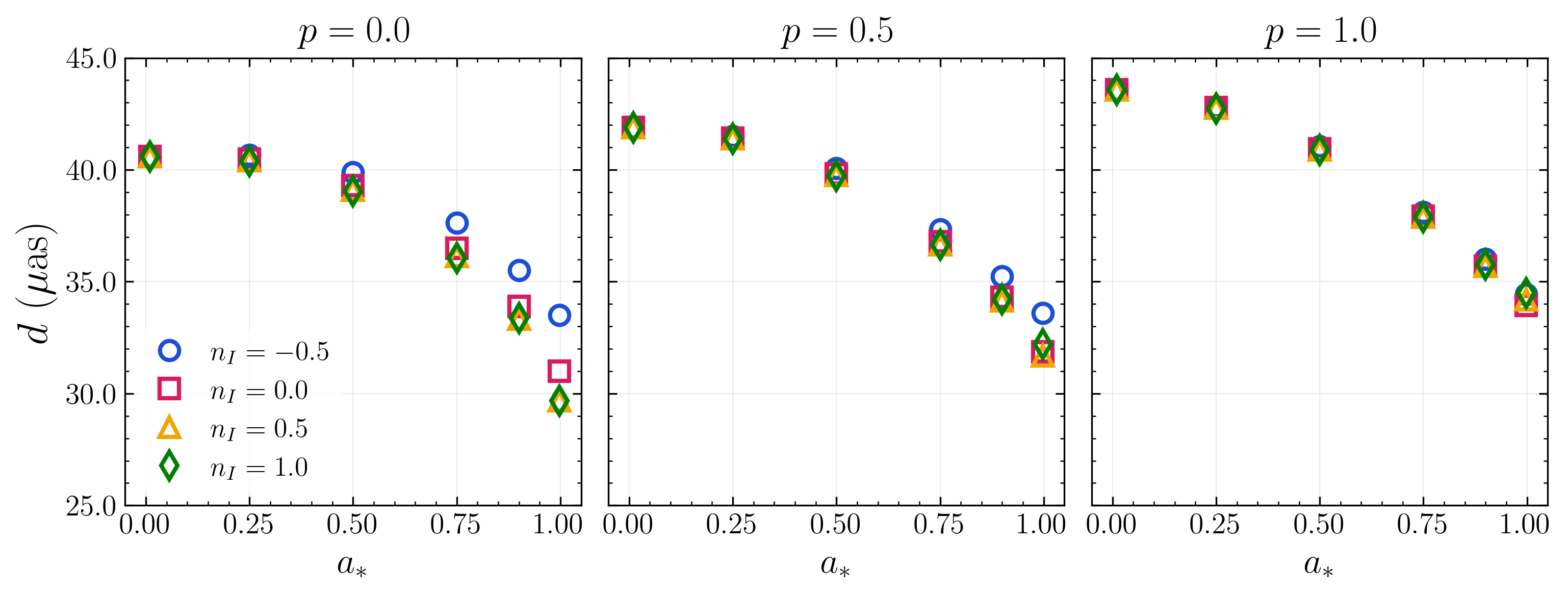}
    \caption{Ring diameter $d$ as a function of black hole spin $a_*$, shown at three values of the flux-concentration index $p$ (panels) and four values of the current-falloff index $n_I$ (colors). Images are convolved with a
    $10\,\mu\mathrm{as}$ FWHM Gaussian kernel.}
    \label{fig:d_vs_spin}
\end{figure*}

Figure~\ref{fig:d_vs_spin} shows the ring diameter as a function of black hole spin for $p=0$, $0.5$, and $1$, with $n_I=-0.5$, $0$, $0.5$, and $1.0$ shown in each panel. Because the diameter and width are measured from images convolved with a $10\,\mu\mathrm{as}$ FWHM Gaussian beam, their precise values depend on the adopted angular resolution; we therefore focus primarily on the relative trends across the parameter space. The diameter decreases systematically with increasing spin for all magnetic-field configurations, but both its overall value and its sensitivity to spin depend strongly on $p$. Increasing $p$ shifts the diameter to larger values across the spin range and reduces the amount by which it decreases toward high spin. 
The dependence on $n_I$ is weaker, with smaller $n_I$ producing larger rings at high spin. The largest separation in the diameter among different values of $n_I$ occurs when $p=0$; the effect decreases as $p$ increases. 

\begin{figure*}[t]
    \centering
    \includegraphics[width=\textwidth]%
        {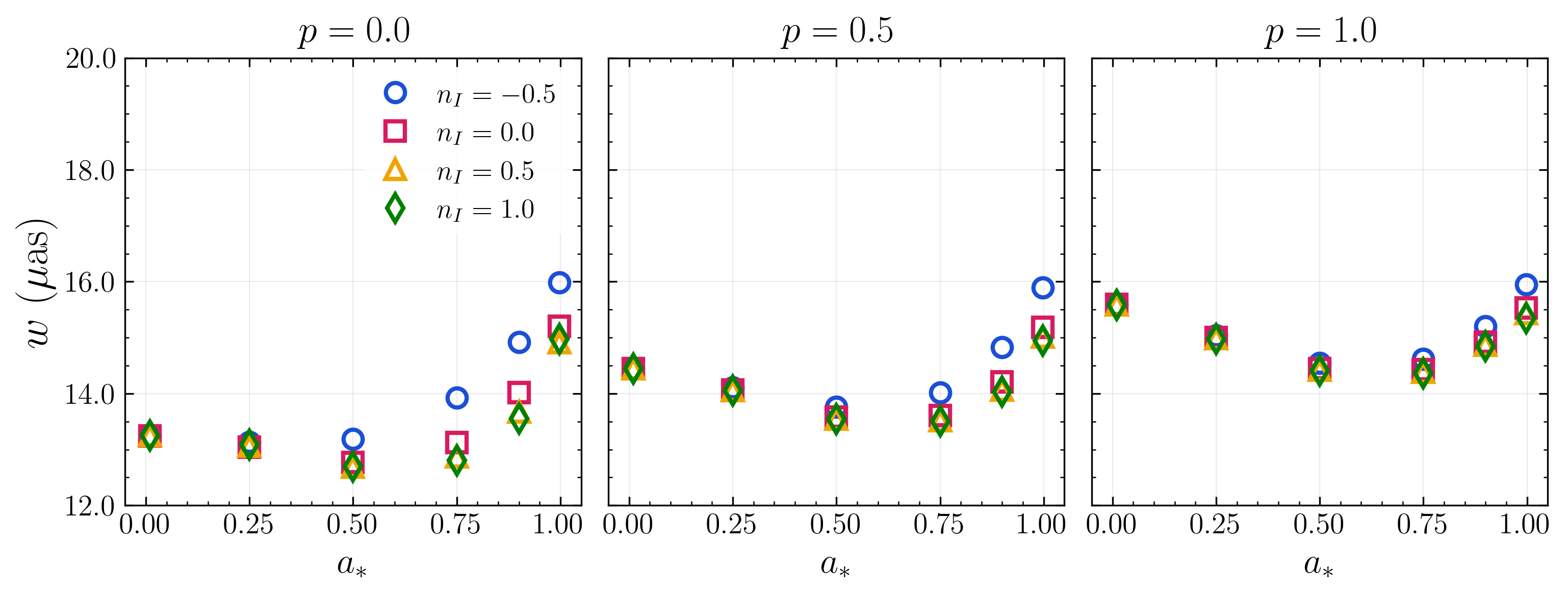}
    \caption{Ring width $w$ as a function of black hole spin $a_*$, shown at three values of the flux-concentration index $p$ (panels) and four values of the current-falloff index $n_I$ (colors). Images are convolved with a $10\,\mu\mathrm{as}$ FWHM Gaussian kernel.}
    \label{fig:w_vs_spin}
\end{figure*}

Figure~\ref{fig:w_vs_spin} shows the corresponding ring width. Unlike the diameter, the width varies non-monotonically with spin, decreasing or remaining nearly constant from low to intermediate spin before increasing toward the higher spins. Increasing $p$ produces a broader ring at low and intermediate spins, while the widths become more similar across the different $p$ values at high spin. As with the diameter, changing $n_I$ produces a smaller effect on the width than changing $p$. Smaller values of $n_I$ produce broader rings at high spin, with the strongest $n_I$ dependence again occurring for the $p=0$ models and weakening toward larger $p$. This is consistent with the increasingly dominant role of the poloidal field in setting the radial emissivity distribution as $p$ increases.

These trends can be understood as the effect of spin and magnetic field geometry on the radial weighting of the synchrotron emission. Increasing $p$ causes the poloidal field to decay more slowly with radius, retaining stronger magnetic fields and therefore greater emissivity at larger radii. This shifts the emission-weighted bright ring outward, producing an overall increase in diameter with $p$ across the spin range, while also reducing the amount by which the diameter decreases as spin increases. The total decrease in diameter from low spin ($a_*\simeq0$) to maximum spin ($a_*\simeq1$) is largest for $p=0$ and becomes smaller as $p$ increases. The lower \(p\) models more strongly weight emission at smaller radii, where changes in both the Kerr photon trajectories and the spin-dependent magnetic field prescription have greater control over the emission-weighted morphology. Additionally, the weaker dependence on $n_I$ is consistent with the toroidal field remaining subdominant over much of the emitting region, with its effect largest for the $p=0$ models where the toroidal component is relatively more important. The non-monotonic behavior of the width reflects a more complicated response of the radial emission profile to spin, but its overall dependence on $p$ follows the same trend of broader emission for more slowly decaying poloidal fields.

\begin{figure*}[t]
    \centering
    \includegraphics[width=\textwidth]%
        {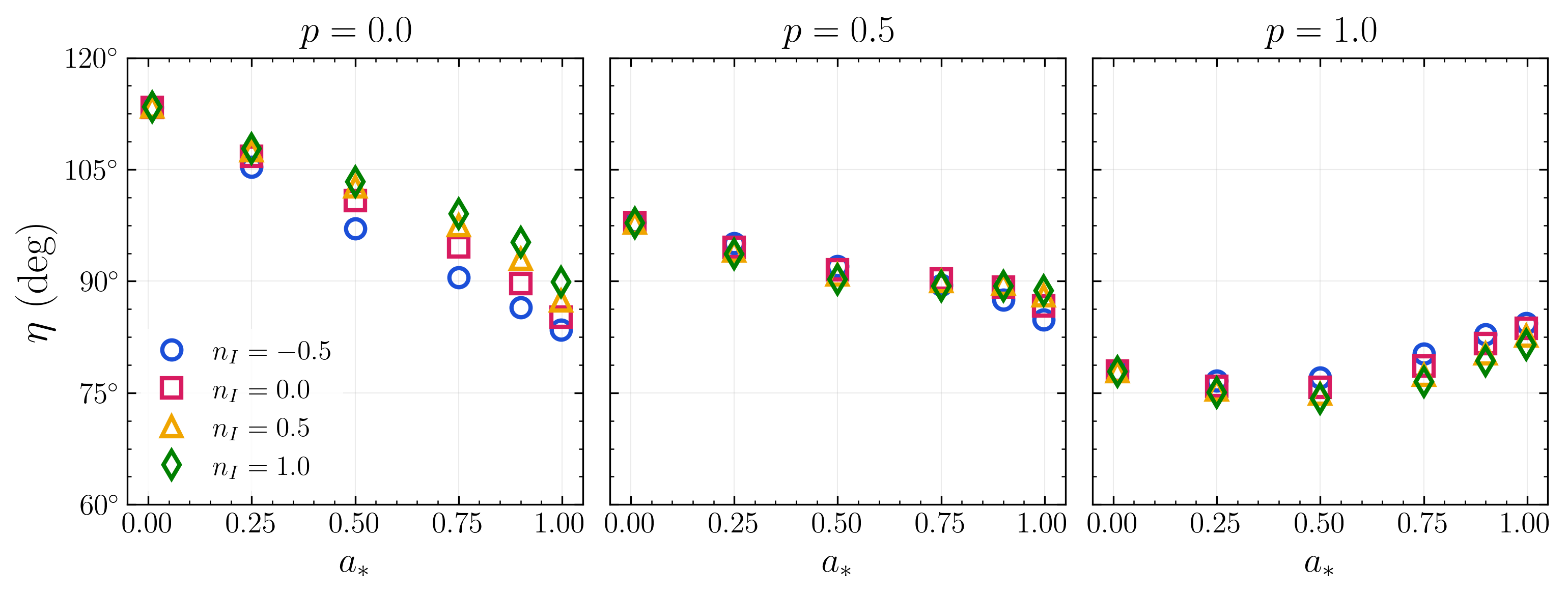}
    \vspace{1.5ex}
    \includegraphics[width=\textwidth]%
        {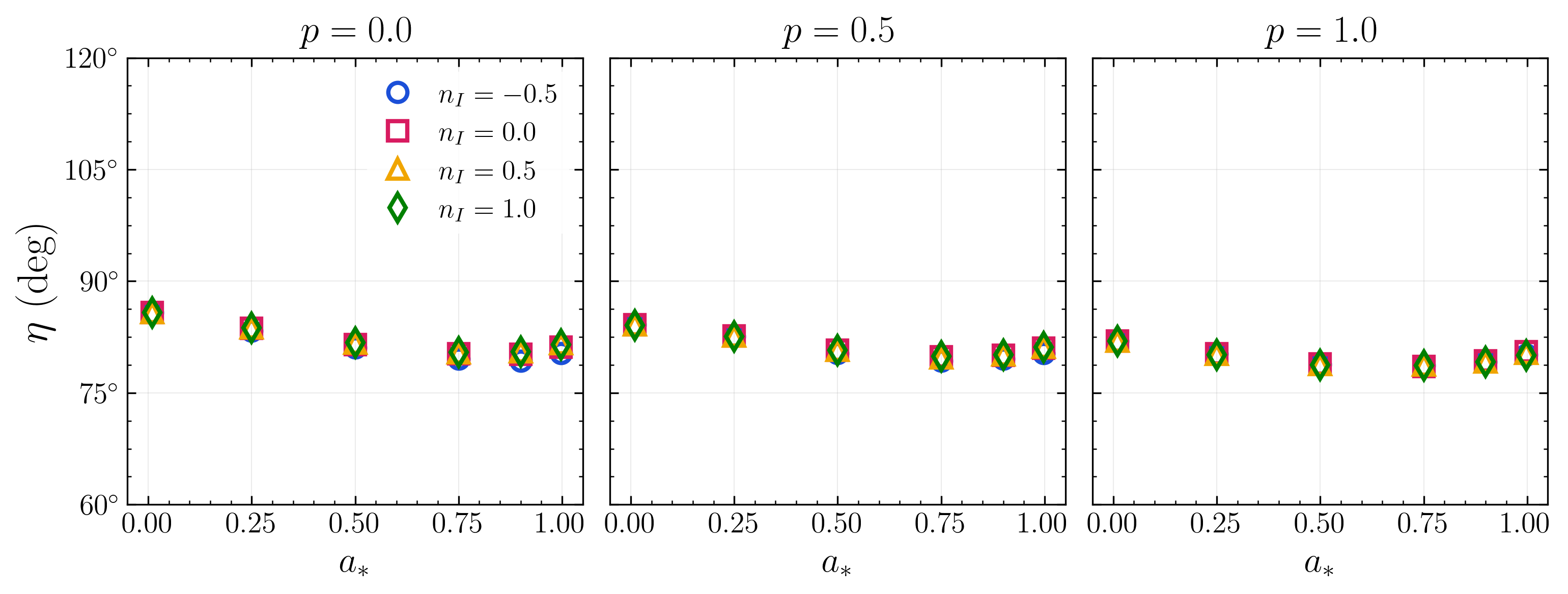}
    \caption{Orientation angle $\eta$ as a function of black hole spin $a_*$, shown at three values of the flux-concentration index $p$ (panels) and four values of the current-falloff index $n_I$ (colors). \emph{Top:} emissivity
    computed with the magnetic field orientation, so that the $\sin\theta_B$ dependence for thermal synchrotron emission is included. \emph{Bottom:} the same models with  $\sin\theta_B$ fixed to $\pi/4$. Images are convolved with a $10\,\mu\mathrm{as}$ FWHM Gaussian kernel.}
    \label{fig:eta_vs_spin}
\end{figure*}

Figure~\ref{fig:eta_vs_spin} shows the ring orientation angle $\eta$ as a function of black hole spin for $p=0$, $0.5$, and $1$, with $n_I=-0.5$, $0$, $0.5$, and $1.0$ shown in each panel.\footnote{Note that $\eta$ is defined CCW relative to the $+\hat{\beta}$ projected black hole spin direction; we have not rotated our images to the observed M87$^*$ position angle.} The upper panels include the pitch-angle dependence of the synchrotron emissivity through $\sin\theta_B$, while $\sin\theta_B$ is fixed in the lower panels. With the $\theta_B$ dependence included, the $p=0$ models show a strong and nearly monotonic decrease in $\eta$ with increasing spin, with increasing separation among the $n_I$ curves at intermediate and high spin. For $p=0.5$, the decrease is weaker and the curves remain more closely clustered. The $p=1$ models behave differently, with $\eta$ decreasing slightly through low and intermediate spin before increasing again toward the highest spins. Across the upper panels, the dependence on $p$ and spin is generally stronger than the dependence on $n_I$. Even at low spin, $\eta$ differs by $\approx35^\circ$ between $p=0$ and $p=1$, demonstrating the strong role played by the poloidal field geometry in setting the observed orientation angle. 

When $\sin\theta_B$ is fixed, the orientation angle shows changes in both the baseline value and the shape of \(\eta(a_*)\), with the effect depending on \(p\). For $p=0$ and $p=0.5$, $\eta$ decreases from low to intermediate and high spin before flattening or increasing slightly toward maximum spin. The $p=1$ models show a similar but more clear turnover behavior, reaching a minimum near $a_*\sim0.75$ before increasing again. Variation in $n_I$ remains a secondary effect, although the separation among the curves becomes more visible in some of the lower-$p$ models at high spin.

The orientation angle tracks the azimuthal location of the brightest part of the emission-weighted ring and therefore reflects the competition between relativistic Doppler boosting and the magnetic-field-dependent weighting of the synchrotron emissivity. In the lower panels, where $\sin\theta_B$ is fixed, the weaker evolution of $\eta$ with spin primarily reflects small changes from the changing velocity field with spin and the radial weighting of the emission; the position angle remains very near $\approx85^\circ$, on the approaching side of the flow. Including the full pitch-angle dependence redistributes the synchrotron emissivity according to the local orientation of the magnetic field relative to the photon wavevector, changing how the magnetic field orientation weights different azimuths of the ring and can shift both the orientation itself and its response to spin. The different behavior across the $p$ panels indicates that the observed orientation angle depends not only on spin, but also on how the magnetic field geometry weights emission around the ring. While the \(n_I\) effects are less dominant, the stronger separation among \(n_I\) models at \(p=0\) indicates that the toroidal component has its greatest influence on the azimuthal emission structure in the horizon-threading geometry.

\begin{figure*}[t]
    \centering
    \includegraphics[width=\textwidth]%
        {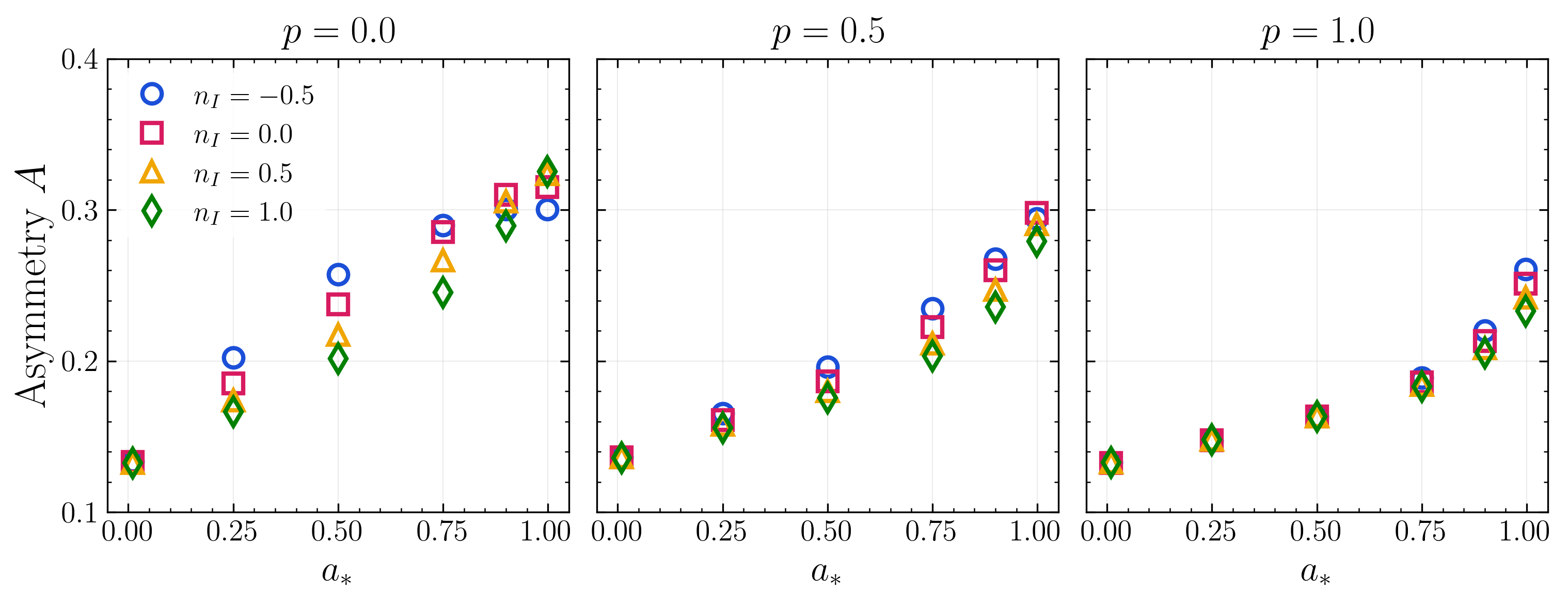}
    \vspace{1.5ex}
    \includegraphics[width=\textwidth]%
        {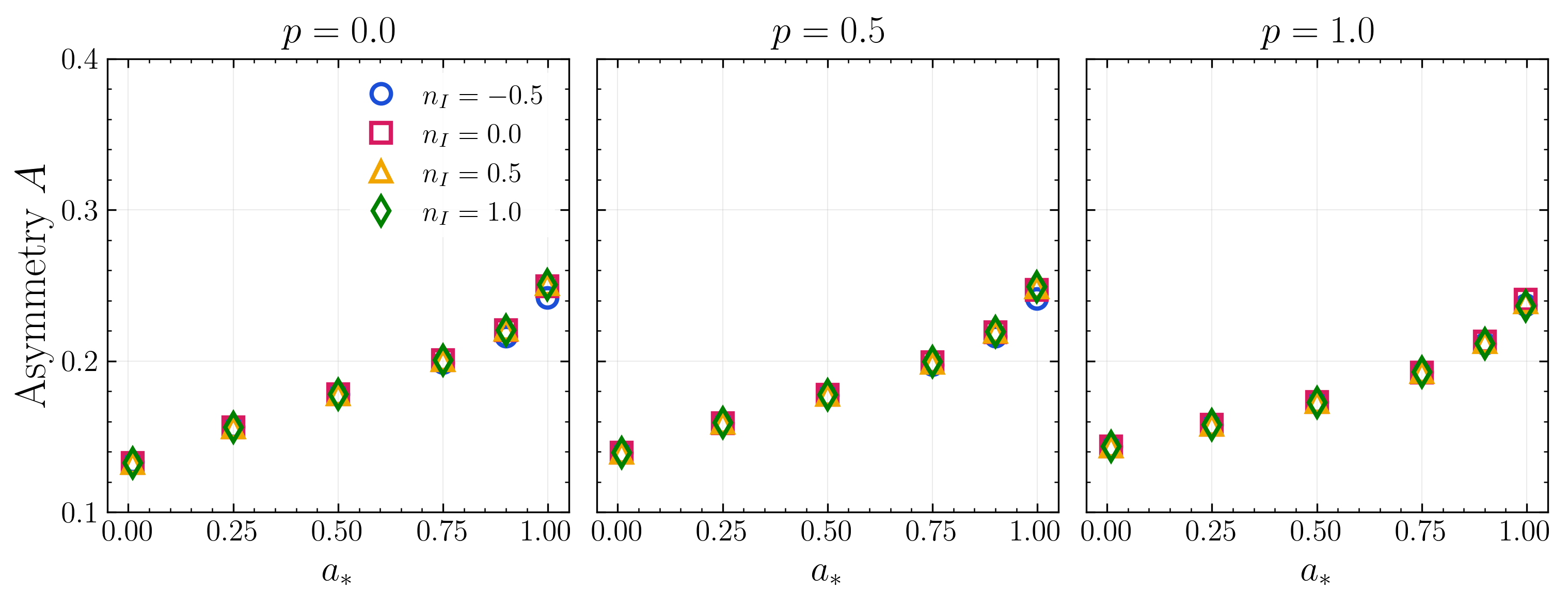}
    \caption{Azimuthal asymmetry $A$ as a function of black hole spin $a_*$, shown at three values of the flux-concentration index $p$ (panels) and four values of the current-falloff index $n_I$ (colors). \emph{Top:} emissivity
    computed with the magnetic-field orientation, so that the $\sin\theta_B$ dependence for thermal synchrotron emission is included. \emph{Bottom:} the same models with
     $\sin\theta_B$ fixed. Images are convolved with a $10\,\mu\mathrm{as}$ FWHM Gaussian kernel.}
    \label{fig:asym_vs_spin}
\end{figure*}

Figure~\ref{fig:asym_vs_spin} shows the azimuthal ring asymmetry $A$ as a function of black hole spin for $p=0$, $0.5$, and $1$, with $n_I=-0.5$, $0$, $0.5$ and $1.0$ shown in each panel. The upper panels include the self-consistent pitch-angle dependence of the synchrotron emissivity through $\sin\theta_B$, while $\sin\theta_B$ is fixed in the lower panels. By comparing the two, we separate asymmetry corresponding to the magnetic field orientation from the asymmetry produced by the underlying relativistic effects and image geometry.

When $\sin\theta_B$ is fixed, the asymmetry increases smoothly with spin for all three values of $p$, from $A\sim0.14$ at low spin to $\sim0.25$ near maximum spin. The curves for different $p$ and $n_I$ remain closely clustered throughout the spin range. This indicates that, in the absence of pitch-angle weighting, the asymmetry is set primarily by the relativistic flow and image geometry, with comparatively little sensitivity to the detailed magnetic field configuration.

By including the full $\theta_B$ dependence, we produce different behavior with maximum values now around $0.24$--$0.32$ at higher spin. The asymmetry now depends on both $p$ and $n_I$ and reaches higher values. For $p=0$, $A$ rises steeply across the spin range, with the strongest separation among the $n_I$ models occurring at intermediate spin. For $p=0.5$, $A$ monotonically increases toward higher spins. The $p=1$ models show a similar increase in asymmetry with higher spin values, but the maximum asymmetry is smaller than the maximum $p=0$ models. Across the $\theta_B$-dependent models, the smaller $n_I$ value models tend to produce somewhat larger asymmetries, especially where the toroidal component remains significant.

The difference between the upper and lower panels shows that including $\sin\theta_B$, which depends on the relative orientation of the photon wavevector and magnetic field, reshapes the distribution of the synchrotron emissivity around the ring. Relativistic Doppler boosting
establishes the basic trend of increasing asymmetry with spin,
but the magnetic geometry modulates the amplitude through the pitch-angle weighting of the emissivity. Without the pitch-angle dependence, the images are relatively insensitive to $n_I$, and the more distinct behavior between the $p$ panels indicates that the observed asymmetry is determined by an interplay between the spin-dependent relativistic flow and the geometry-dependent pitch-angle weighting of the emission. The enhancement from pitch-angle weighting is largest for the $p=0$ models and nearly absent for the $p=1$ models. 

\begin{figure*}[t]
    \centering
    \includegraphics[width=\textwidth]%
        {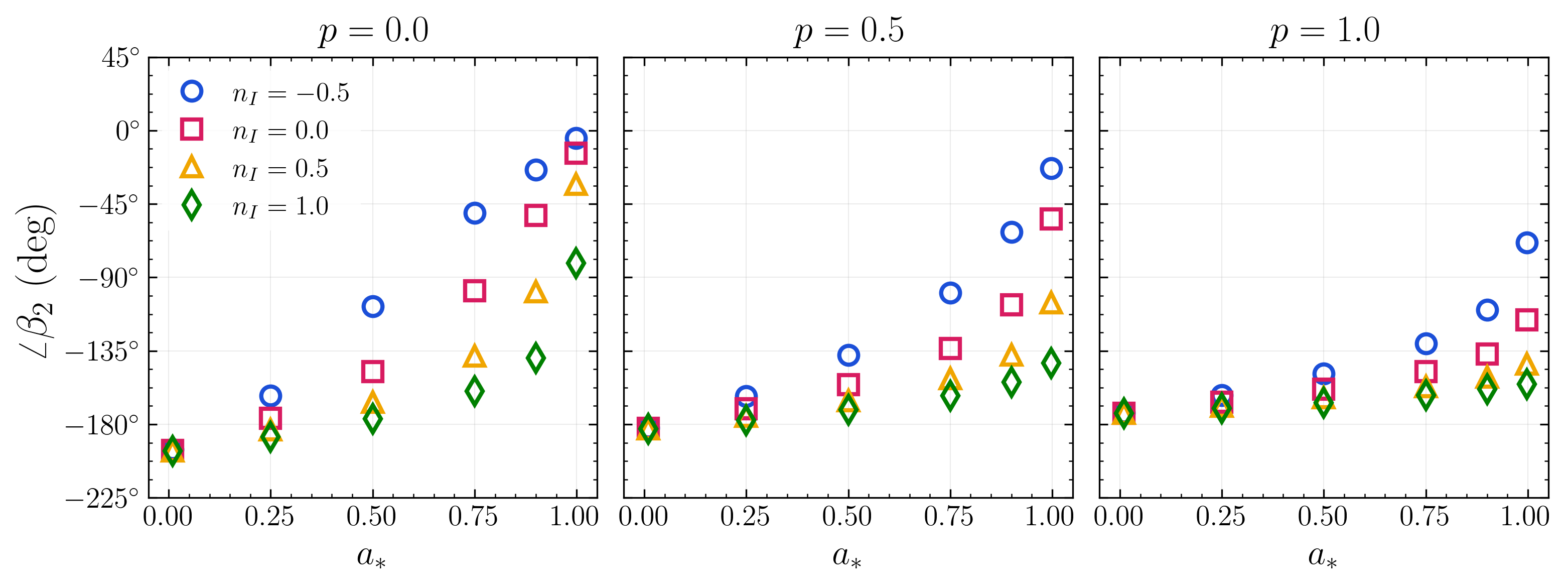}
    \caption{Polarimetric phase $\angle\beta_2$ as a function of black hole spin $a_*$, shown at three values of the flux-concentration index $p$ (panels) and four values of the current-falloff index $n_I$ (colors). The phase is given
    in degrees, unwrapped onto a continuous branch so that values near $-\pi$ are not split across the axis. Images are convolved with a $10\,\mu\mathrm{as}$ FWHM Gaussian kernel.}
    \label{fig:argbeta2_vs_spin}
\end{figure*}

Figure~\ref{fig:argbeta2_vs_spin} shows the polarimetric phase $\angle\beta_2$ as a function of  spin for $p=0$, $0.5$, and $1$, with $n_I=-0.5$, $0$, $0.5$ and $1.0$ shown in each panel. At low spin, all models begin with $\angle\beta_2$ close to $-\pi$, corresponding to a largely azimuthally ordered polarization pattern. As the spin increases, the toroidal field winds up in all cases, driving evolution of $\angle\beta_2$ toward 0, but the rate of this evolution in $\angle\beta_2$ changes substantially with magnetic field geometry. In the $p=0$, $n_I=0$ constant-current monopole model, $\angle\beta_2$ shifts by nearly $180^\circ$ over the full range of spin; the phase evolves even more quickly with spin when $n_I<0$. In general, all $p=0$ models show the strongest spin effects on $\angle\beta_2$, as expected from their systematically weaker poloidal fields in Figure~\ref{fig:bfield_radial}.

The $p=0.5$ models show a similar but weaker trend to the $p=0$ models. For $p=1$, $\angle\beta_2$ remains much closer to $-\pi$ over most of the spin range, with substantial departures
occurring only at high spins for $n_I \lesssim 0$, indicating a weaker polarimetric response to increasing
spin in the paraboloidal disk-threading model. The disk-threading ($p>0$) models with Keplerian-motivated current $n_I=3/2-p$ evolve by only $30$--$40^\circ$ over the full range, in sharp contrast to the large $\approx180^\circ$ evolution seen in the horizon-threading monopole model with constant current ($p=0$, $n_I=0$). 

The current-falloff index creates another systematic dependence within each poloidal configuration. At fixed $p$ and spin, increasing $n_I$ tends to keep $\angle\beta_2$ closer to $-\pi$, while for smaller and negative $n_I$ values, the phase increases farther away from $-\pi$. The separation also becomes larger toward high spin. Larger $n_I$ suppresses the toroidal magnetic field component more rapidly with radius, thus the corresponding polarization pattern remains more strongly dependent on the poloidal field. By contrast, in smaller-$n_I$ models, the toroidal component persists over a larger radial region, producing greater winding of the polarization structure and a larger increase of $\angle\beta_2$ from the purely azimuthal pattern.

We find that spin sensitivity changes as we continuously vary the magnetic field geometry. Increasing $p$ makes the emitting region more poloidally dominated, while increasing $n_I$ causes the toroidal component to decay more rapidly with radius. Both of these effects keep $\angle\beta_2$ closer to $-\pi$. In contrast, lower $p$ and smaller $n_I$ allow stronger toroidal winding and a much larger change in $\angle\beta_2$ with spin. These trends are consistent with the interpretation of $\angle\beta_2$ as a description of magnetic-field winding \citep{Palumbo_2020,Chael2023}, where previous studies have shown that black hole spin can affect polarization patterns through its influence on the magnetic field structure \citep{wong2025,emami2023}, and our results further show that the strength of this spin and polarization relationship depends on the assumed poloidal and toroidal field geometry.

In our prescription, part of this spin dependence is introduced explicitly through the normalization of the toroidal current by the Znajek regularity condition. Because the current normalization depends on the horizon angular velocity, increasing spin increases the magnitude of the toroidal-current normalization and therefore strengthens the toroidal winding in our model. Thus, the spin dependence found here should be interpreted within this specific magnetic field prescription. Our model of a continuous, horizon-normalized current is a best-case scenario for spin signatures in disk-threading models (Section~\ref{sec:normalization}), as the toroidal field of the disk-threading field lines still carries a spin signature. In more general models where normalization is not fixed by the Znajek condition, the relationship between spin and $\angle\beta_2$ would likely be even weaker.

The enhanced $n_I$ sensitivity of the $p=0$ models is particularly apparent in $\angle\beta_2$. Allowing the poloidal geometry to move away from the $p=0$ horizon-threading configuration weakens the sensitivity to the toroidal-current prescription, demonstrating that the assumed magnetic field geometry plays an important role in determining the observable polarization response.

Across the observables, we find that magnetic field geometry modifies both the spatial and angular distribution of the synchrotron emission through changes in the field strength and orientation. The ring diameter and width respond mainly to changes in the radial weighting of the emission and show a dependence on both spin and the flux-concentration index $p$, with a weaker dependence on $n_I$. The asymmetry and orientation are more sensitive to the angular structure of the magnetic field and to the $\theta_B$ dependence of the synchrotron emissivity, while the polarimetric phase $\angle\beta_2$ is particularly sensitive to the relative poloidal and toroidal field structure.

A common trend across the observables is that the dependence on $n_I$ is strongest for the $p=0$ models and becomes weaker as $p$ increases. In the $p=0$ case, the equatorial emitting region is threaded by a single black-hole-anchored monopolar field line, whereas for $p>0$ the equatorial emission samples field lines anchored at different radii outside the horizon. As $p$ increases, the more slowly decaying poloidal field increasingly dominates the emitting region, reducing the relative effect of changes in the toroidal-current prescription. Thus, variation in $p$ generally produces the larger changes across the observables, while the influence of $n_I$ is strongest in the horizon-threading $p=0$ configuration.

Notably, the response of $\angle\beta_2$ to black hole spin changes substantially across the parameter space, demonstrating that the observable spin dependence itself depends on the assumed magnetic-field geometry. Together, these results show that magnetic geometry affects not only the image morphology and polarization structure, but also the sensitivity of horizon-scale observables to black hole spin.
 
\section{Discussion}
\label{section:discussion}

In this work, we implemented a physically motivated thermal synchrotron emission model coupled with a parameterized magnetic-field geometry into the \texttt{kgeo} general relativistic ray-tracing framework. We extend previous semi-analytic studies \citep{Desire25,Saurabh25} by parameterizing the poloidal and toroidal magnetic field components simultaneously and varying them through the flux-concentration index $p$ and current-falloff index $n_I$. This allows us to interpolate continuously between mixed magnetic field geometries and isolate their effects on horizon-scale image observables while holding the plasma and velocity prescriptions fixed.

Across the explored parameter space, we find systematic variations in both total intensity morphology and polarization structure. Increasing $p$ causes the poloidal magnetic field to decay more slowly with radius, increasing the contribution of emission from larger radii, altering the diameter and width of the emission-weighted bright ring. In contrast, decreasing $n_I$, including into the negative $n_I$ regime, allows the toroidal component to persist at larger radii and produces more strongly wound polarization structure. These trends are consistent with previous semi-analytic work showing that magnetic field geometry can modify both intensity and polarization morphology \citep{Saurabh25}, while extending those results to a continuous family of mixed poloidal and toroidal configurations.

The quantitative diagnostics show that the response depends on both magnetic geometry and black hole spin. The ring diameter tends to decrease with increasing spin, but the magnitude of this change depends on $p$, with larger $p$ models retaining larger diameters at high spin. The ring width shows a more complicated dependence on spin, but again with stronger variation across $p$ than across $n_I$. These results are consistent with the idea that the ring morphology depends on the underlying Kerr photon trajectories and the radial weighting of the synchrotron emissivity \citep{Desire25,Chael2021}. The dependence of ring morphology on $p$ is one example of the interplay between spacetime and emission structure in semi-analytic inference studies \citep{Saurabh25,Desire25}, where $p$ changes where synchrotron emission is weighted relative to those spacetime-defined structures.

This dependence is also relevant for EHT measurements of the black hole mass, which requires calibrating the relationship between the observed ring diameter and the shadow scale using simulated emission models \citep{EHTM87VI,EHTSgrAV,EHTSgrAVI}. Our results show that changes in magnetic field geometry alone can shift the emission-weighted ring diameter even with the underlying spacetime fixed, demonstrating one source of astrophysical model dependence in this calibration. Recent work has similarly emphasized that theoretical uncertainty in the mapping between bright-ring and shadow size is an important limitation for EHT mass measurements and tests of general relativity \citep{medeiros2026}.

The azimuthal asymmetry demonstrates how the magnetic field changes the observable emission. The relativistic flow establishes the generally monotonic spin trend, while magnetic-field-dependent synchrotron weighting changes its magnitude and introduces additional $p$ and $n_I$ dependence. When $\sin\theta_B$ is fixed in the synchrotron emissivity, the asymmetry varies relatively smoothly with spin and shows less dependence on $n_I$. Including the full pitch-angle dependence introduces stronger variation with both $p$ and $n_I$. The effect of the pitch-angle dependence is also pronounced in the orientation angle $\eta$, where including $\sin\theta_B$ changes both the overall orientation and the shape of its dependence on spin, with the response varying across $p$ and, more weakly, $n_I$. This indicates that magnetic field orientation can redistribute the synchrotron emissivity around the ring and modify both the strength and azimuthal location of the brightest emission. Our results suggest that models that do not include explicit field geometry \citep[e.g.,][]{Desire25} underestimate the dependence of $A$ and $\eta$ on the magnetic field and likely give too tight a correlation of these parameters with spin alone across the model space. 

Strong magnetic-field and geometry dependence appears in the polarimetric phase $\angle\beta_2$. Previous work has shown that $\angle\beta_2$ describes the winding of the near-horizon magnetic field and, in specific field configurations, can have a systematic dependence on black hole spin \citep{Palumbo_2020,Chael2023,wong2025}. We see this spin dependence well in the lower $p$ models, specifically when $n_I$ is small or negative and the toroidal component persists to larger radii. However, as $p$ or $n_I$ increases and the emitting region becomes more poloidally dominated, $\angle\beta_2$ remains closer to $-\pi$ and its response to spin becomes weaker. The spin-dependence of $\angle\beta_2$ persists in disk-threading field models but is strongly reduced: from $a_*\approx0$ to $a_*\approx 1$, $\angle\beta_2$ shifts by $\approx180^\circ$ in the constant-current monopole model (used in, e.g., \citealt{Chael2023} and \citealt{wong2025}), but only by $\approx30$--$40^\circ$ for disk-threading models with $n_I=3/2-p$, motivated by the Keplerian angular velocity and Equation~\ref{eq:tchekhovskoy_condition}.

Our results suggest that the spin and polarization relation depends on the assumed magnetic field geometry of the model. The spin effects in our model should be interpreted within the adopted magnetic field prescription, as the toroidal current is normalized through the Znajek condition. 
Because our continuous, horizon-normalized current model is a best-case scenario for spin signatures in disk-threading field models (Section~\ref{sec:normalization}), the weak spin dependence we find is likely an upper limit. If the current on disk-threading field lines were not influenced by the Znajek condition at the horizon, the spin signature in $\angle\beta_2$ would likely be much weaker. 

The interpretation of our results is consistent with GRMHD and analytic studies that find the structure of the polarization pattern is controlled primarily by the magnetic field geometry, with part of the spin dependence coming through spin-dependent changes in the field \citep{emami2023,wong2025}. Recent semi-analytic spin inference studies show that polarization constraints can depend on the assumed velocity and magnetic field configurations \citep{Bernshteyn2026p2}. Our parameterization is useful for investigating this because $p$ and $n_I$ can be varied independently while the velocity and plasma prescriptions remain constant, allowing the effect of magnetic geometry and spin to be isolated directly.

The comparison with the time- and azimuthally averaged MAD GRMHD simulation \citep{wong2025} shows further that the semi-analytic velocity and magnetic field prescriptions reproduce representative radial trends while allowing the flexibility to vary their components independently. 
The MAD field winding in Figure~\ref{fig:grmhd_comparison} is best matched by $n_I\lesssim0$ models, the regime  $\angle\beta_2$ depends most strongly on spin. Spin inferences from MAD simulations in GRMHD libraries implicitly rely on the fields in the emission being horizon-connected and strongly wound by black hole spin. Our model allows us to weaken that assumption, providing a controlled framework for determining which aspects of the field and flow produce different observable signatures rather than reproduce the full turbulent structure of a GRMHD flow. This can complement GRMHD studies, where the magnetic field, velocity, and plasma thermodynamics evolve simultaneously and are more difficult to vary independently. 

The differences we find across our model space are large compared with the precision of current measurements from the EHT, including systematic differences from image reconstruction algorithms. In the most recently published 2021 EHT observations of M87$^*$, the $1\sigma$ error bars on the ring diameter, asymmetry, orientation angle, and $\angle\beta_2$ are $\approx2\,\mu$as, $\approx0.015$, $\approx4^\circ$, and $\approx6^\circ$, respectively (\citealt{EHTC2025}, Table 2). In our models, varying $p$ alone shifts the ring diameter by up to $\approx5\,\mu$as and $\eta$ by up to $\approx35^\circ$ at fixed spin; the spin-driven evolution of $\angle\beta_2$ in our models ranges from $\approx30^\circ$ to $\approx180^\circ$ depending on the field geometry. The theoretical uncertainty in our model space of magnetic-field configurations therefore dominates over measurement uncertainty when attempting spin inferences from these observables. However, our models neglect the turbulent variability seen in the EHT observations and GRMHD simulations; $\eta$ and $\angle\beta_2$ both shift by tens of degrees between the 2017, 2018, and 2021 observations of M87$^*$ \citep{EHTC2025}. To accurately make parameter inferences from our models, we need time-averaged measurements of the M87$^*$ image properties. As the EHT accumulates observational epochs through repeated observing runs, we will obtain better measurements of the average image properties; the recently completed multi-month monitoring campaign of M87$^*$ in 2026 \citep{EHTMOVIE} will also provide a time-averaged image over $\approx250$ gravitational timescales. 

Ultimately, these results reinforce the understanding of magnetic geometry as a source of structure in horizon-scale synchrotron images, showing that magnetic geometry can modify the observables and also their sensitivity to black hole spin. Semi-analytic models provide a useful complement to GRMHD simulations by allowing the separate contributions of spacetime, plasma dynamics, and magnetic-field geometry to be isolated and interpreted.

There are several physically meaningful directions in which this work can be extended. 
An immediate next step is to test alternative prescriptions for the poloidal current where disk-threading field lines are not normalized by the horizon Znajek condition. 
The current model restricts the emission to the equatorial plane, neglecting jet emission, vertical disk structure, and time variability. 
Extending the framework to non-equatorial emission \citep[e.g.,][]{Chang2024} would allow a more direct comparison with models with vertically extended plasma. Further analysis of the spatial distribution of $\theta_B$ would also help understand geometry-dependent changes in asymmetry and the more complicated behavior of the orientation angle $\eta$, and determine how the local field orientation produces the observed changes in synchrotron emissivity. Future extensions could also incorporate more complex plasma dynamics and full polarized radiative transfer effects, allowing closer comparisons with GRMHD simulations and EHT observations. 

\section{Conclusion}
\label{section:conclusion}
We develop a semi-analytic synchrotron model for black hole images that continuously varies the poloidal and toroidal magnetic field structure through the parameters $p$ and $n_I$, interpolating between horizon-threading and disk-threading field lines. In all models, the poloidal current is normalized by the Znajek condition at the horizon, but its falloff with $r$ is determined by the index $n_I$. Our models allow us to explore different magnetic geometries while the bulk plasma and velocity prescriptions are fixed.
The flux-concentration index $p$ primarily controls the radial weighting of the emission. Larger $p$ produces a more slowly decaying poloidal field, strengthening the emission at larger radii, and also modifying the ring diameter and width. These effects also change how strongly the ring morphology responds to black hole spin. The current-falloff index $n_I$ controls the persistence of the toroidal field and has its strongest effect on the polarization structure. Smaller and negative $n_I$ values produce stronger toroidal winding over a larger radial region and produce more strongly spiraled polarization patterns.
The azimuthal asymmetry results show that magnetic field orientation modifies the observed intensity morphology, and the overall trend with spin remains similar. With or without the synchrotron pitch-angle dependence through $\sin\theta_B$, the asymmetry tends to increase monotonically with spin, suggesting that relativistic Doppler boosting is the primary driver of this trend. Including the full $\sin\theta_B$ dependence changes the magnitude of the asymmetry and increases its dependence on $p$ and $n_I$, showing that magnetic field geometry redistributes the synchrotron emission around the ring. The effect of the pitch-angle dependence is more pronounced in the orientation angle $\eta$, which shows a more complicated and nonmonotonic dependence on spin and magnetic field geometry.

A major result is that the relationship between black hole spin and the polarimetric phase $\angle\beta_2$ depends strongly on magnetic field geometry. We find the lower $p$ and toroidally persistent models show a strong $\angle\beta_2$ response to spin, while more poloidally dominated configurations show a much weaker response.
From $a_*\approx 0$ to $a_*\approx 1$, $\angle\beta_2$ shifts by $\approx180^\circ$ in the constant-current monopole model used in past work to model GRMHD simulations \citep{Chael2023}. However, in disk-threading models with Keplerian-motivated currents following the \citet{Tchekhovskoy_2008} prescription, $\angle\beta_2$ only shifts by $30$--$40^\circ$ with spin. Because the toroidal field in our disk-threading model is still ultimately set by the Znajek condition, the shift would likely be yet weaker in models that relax this assumption.

Magnetic geometry must be accounted for when using polarization to infer black hole spin.
The differences across our model space exceed the precision of current EHT measurements. While robust comparisons will require time-averaged image properties from long-term monitoring, our results suggest that theoretical uncertainty in the field configuration will likely dominate spin inference from polarization and total intensity image features, unless the field configuration can be constrained with other observables.

Overall, this work shows that magnetic field geometry is important when connecting horizon-scale observables to the underlying properties of a black hole. By varying the poloidal and toroidal field structure independently within a controlled semi-analytic framework, we show how magnetic geometry changes both the observed image and polarization structure and their response to black hole spin. These results also motivate the incorporation of a broader range of magnetic field configurations when interpreting current and future horizon-scale observations and show the value of semi-analytic models for identifying and understanding black hole and plasma properties.

\software{\texttt{kgeo} \citep{Chael2021, kgeo},
\texttt{eht-imaging} \citep{Chael2016,Chael2018,eht-imaging},
NumPy \citep{NumPy2020},
SciPy \citep{SciPy2020},
Matplotlib \citep{Matplotlib}}

\begin{acknowledgements}
We thank George Wong for insightful feedback and for providing the GRMHD data first published in \citet{wong2025} in Figure~\ref{fig:grmhd_comparison}. 
AC was supported by the Villum Fonden
grant No. 82533, and by the Princeton Gravity Initiative.
\end{acknowledgements}

\appendix
 
\section{Image Observables}
\label{app:stats_defs}
We measure ring parameters with the \texttt{REx} module in \texttt{eht-imaging} following \citet{Akiyama_2019_IV,Chael_thesis}. In this Appendix, $(r,\theta)$ denote polar coordinates on the image plane, with $\theta$ measured east of north. In \texttt{REx}, the ring is identified by finding the center about which radial brightness profiles peak at a similar radius.

The radius of peak brightness along each radial slice is:
\begin{equation}
r_{\mathrm{pk}}(\theta;x,y) = \arg\max _{r} \, I(r,\theta;x,y),
\end{equation}
and we take the mean $\bar{r}_{\mathrm{pk}}(x,y)$ and standard deviation $\sigma_r(x,y)$ over all slices of constant $\theta$.
The ring center is identified by finding the point at which the normalized radial peak dispersion is minimized
 
\begin{equation}
(x_0, y_0) = \arg\min_{(x,y)} \frac{\sigma_r(x,y)}{\bar{r}_{\mathrm{pk}}(x,y)}.
\end{equation}
 
The ring diameter is twice the average peak radius taken from the identified center
 
\begin{equation}
d = 2\, \bar{r}_{\mathrm{pk}}(x_0, y_0).
\end{equation}
The ring width is defined as the radial thickness of the bright region, computed as the full width at half maximum (FWHM) of each individual radial intensity profile about the identified ring center, averaged over azimuthal angle $\theta$:
\begin{equation}
w = \left\langle \mathrm{FWHM}(\theta) \right\rangle_{\theta}.
\end{equation}

The ring orientation angle is defined as the position angle of the brightest part of the ring, measured around the ring relative to north on the sky, which is calculated
from the first circular moment of the azimuthal brightness profile, averaged over radii $r_{\rm in}\le r\le r_{\rm out}$.
 
\begin{equation}
\eta = \left\langle \mathrm{Arg}\left[\int_0^{2\pi} I(r,\theta)\,e^{i\theta}\,d\theta\right]\right\rangle_{r_{\rm in}\le r\le r_{\rm out}}
\end{equation}
 
The azimuthal asymmetry, quantifying how uneven the brightness is around the ring, is computed using the azimuthal brightness profile of the ring and a similar procedure to that used to obtain the orientation angle
 
\begin{equation}
A = \left\langle \frac{\left|\int_0^{2\pi} I(r,\theta)\,e^{i\theta}\,d\theta\right|}{\int_0^{2\pi} I(r,\theta)\,d\theta}\right\rangle_{r_{\rm in}\le r\le r_{\rm out}}.
\end{equation}
 
The polarimetric mode coefficient quantifies the dominant twisting of the linear polarization pattern around the image, which is defined as the second azimuthal Fourier mode of the complex linear polarization around the ring~\citep{Palumbo_2020}
 
\begin{equation}
\beta_m = 
\frac{1}{I_{\mathrm{ann}}}
\int_{\rho_{\min}}^{\rho_{\max}}
\int_{0}^{2\pi}
\mathcal{P}(\rho,\varphi)\,
e^{-im\varphi} \,
\rho \, d\varphi \, d\rho,
\end{equation}
where $\mathcal{P}=Q+iU$ and $I_{\rm ann}$ is the total Stokes $I$ flux density in the annulus. We integrate over the full image, with polar coordinates centered at the $\alpha=\beta=0$ origin rather than at the ring center found by \texttt{REx}.

The phase of $\beta_2$ characterizes the dominant orientation of the linear polarization pattern relative to the radial direction. Under this polarization convention, $\arg(\beta_2)=0$ corresponds to a radial pattern, while $\arg(\beta_2)=\pm\pi$ corresponds to an azimuthal pattern. Intermediate phases describe spiral polarization structures of different handedness. 

\bibliography{refs}
\bibliographystyle{aasjournalv7.1}
 
\end{document}